\documentclass[aps,prx,reprint,superscriptaddress,longbibliography,floatfix,nofootinbib]{revtex4-2}

\usepackage[T1]{fontenc}
\ifdefined\XeTeXversion\else\usepackage[utf8]{inputenc}\fi
\usepackage{lmodern}
\usepackage{amsmath,amssymb,mathtools}
\usepackage{graphicx,xcolor,booktabs,listings}
\usepackage{tikz}
\usetikzlibrary{arrows.meta,positioning,calc}
\definecolor{UPMBlue}{HTML}{006699}
\definecolor{Teal}{HTML}{007D7B}
\definecolor{Coral}{HTML}{C94842}
\definecolor{Purple}{HTML}{7350A2}
\definecolor{Amber}{HTML}{B07100}
\definecolor{Slate}{HTML}{526171}
\newtheorem{proposition}{Proposition}
\newtheorem{theorem}{Theorem}
\newtheorem{corollary}{Corollary}
\newcommand{\ex}{\mathbb E}
\newcommand{\ind}{\mathbf 1}
\newcommand{\Loss}{\Lambda}
\newcommand{\Coinc}{\Pi}
\newcommand{\Corr}{\Gamma}
\newcommand{\MCN}{R_{\mathrm{MC}}}
\newcommand{\proofend}{\hfill$\square$\par}
\newcommand{\arsinh}{\operatorname{arsinh}}
\begin{document}
\raggedbottom

\title{Statistical intrusion detection in quantum key distribution\\
through calibrated tests of channel integrity}
\author{Jos\'e Luis Rosales Bejarano}
\email{joseluis.rosales@upm.es}
\affiliation{Grupo de Investigaci\'on de Informaci\'on y Computaci\'on Cu\'antica (GIICC),\\Universidad Polit\'ecnica de Madrid, Madrid, Spain}
\date{22 December 2026}

\begin{abstract}
An intruder can disturb the quantum correlations used for key
generation while the receivers continue to register detections at
the expected rate. We present a statistical method for detecting
such intrusions in quantum key distribution (QKD) links. An initial
calibration under trusted conditions establishes the expected
measurement statistics of each link. We compare new records with
this reference, control the probability of false alarms across the
network and calculate the probability of detecting a specified
intervention for a given sample size.

For partial intercept--resend in BBM92 and BB84, the excess error
rates in two complementary bases determine the fraction of signals
intercepted and the intruder's basis preference under the calibrated
response model. We derive the conditions for this reconstruction
with general projective measurements and identify the corresponding
observables and limits for E91, B92, measurement-device-independent
and continuous-variable QKD.

In a BBM92 simulation using the MadQCI L8 optical budget, the
interception of $10\%$ of signals raises the two observed error rates from
$1.87\%$ to $5.21\%$ and $3.28\%$. For this intervention, the model
predicts a detection probability above $99.9\%$ in one assessment
of $10\,000$ accepted coincidences at a network-wide false-alarm
level of $5\%$. From $500\,000$ coincidences we estimate
that $9.85\%$ of signals were intercepted and that $29.63\%$ of
interceptions used the $Z$ basis, compared with the imposed $30\%$.
An integrity alarm prompts investigation of a possible intrusion
or equipment fault. The protocol's security proof governs whether
the users can distil a secret key.
\end{abstract}
\maketitle

\section{Introduction}
\label{sec:introduction}

An intruder can intercept and resend some of the signals on a
quantum key distribution (QKD) link without an appreciable change
in the photon detection rate. The first sign of intrusion may be a
change in the correlations between Alice's and Bob's data, even
while the protocol can still generate a secret key. An operator
must decide when to investigate. Waiting until the protocol aborts
risks missing an earlier warning. Suspending service after every
fluctuation can needlessly disrupt the supply of fresh keys.

We use an \emph{initial calibration under trusted conditions} to
make this decision for each link. On a network such as
MadQCI~\cite{madqci2024,switching2026,linkingeurope}, the optical
route, source, receiver noise and efficiencies all affect the
expected measurements. We fix the settings, event selection and
sampling plan and establish a reference distribution. We use
\emph{channel-integrity failure} to mean a departure from that
distribution under the same operating conditions. A statistical
alarm calls for an investigation. Misalignment, detector drift
and changes in loss can also produce an alarm.

\subsection{From a monitoring requirement to an alarm}

ITU-T Y.3804 assigns the detection of eavesdropping attempts to
the QKD network manager (clause~9.2.1). It describes a rise in
the quantum bit error rate (QBER) above a threshold as a reason
to consider rerouting, and distinguishes a link alert from the
subsequent diagnosis and reconfiguration (clauses~8.1, 8.2
and~10.1.1)~\cite{itu3804}. ITU-T Y.3806 recommends measuring
and analysing QBER as part of quality-of-service
monitoring~\cite{itu3806}.

The corresponding ETSI specifications address how the network
reports measurements and events. ETSI GS QKD~015 provides for
link statistics, including QBER, and performance updates to a
software-defined networking controller~\cite{etsi015}. ETSI GS
QKD~018 (clause~5.5) allows the orchestrator to configure
performance thresholds and receive notifications when they
are crossed~\cite{etsi018}. The operator still has to decide how many
errors in a given sample justify a warning on a particular link.

We propose a statistical decision rule for the monitoring
function in Y.3804. For one planned assessment let $F_j$ denote an alarm on link $j$,
$\mathcal J_0$ the links that follow their reference laws and
$N$ the sample size on the monitored link. We bound the
probability of any false alarm across the network and evaluate
the probability of detecting a specified disturbance $\mathbf w$,
\begin{align}
 P_{\rm FA}&=\Pr\!\left(\bigcup_{j\in\mathcal J_0} F_j\right)
              \le\alpha,\nonumber\\
 P_{{\rm D},j}(\mathbf w;N)&=\Pr(F_j\mid \mathbf w,N).
 \label{eq:operating-pair}
\end{align}
The second probability describes how often the monitor would
flag the affected link if the disturbance were present.
Attributing an observed alarm to an intruder would also require
information about the incidence of intrusions and competing faults.

For example, consider the BBM92 simulation of the Quevedo--Quijano
span (L8) of MadQCI~\cite{optical2026}. The calibrated QBER is
$1.87\%$ in each basis. For 27 tests across nine links and a
network false-alarm budget of $5\%$, suppose that $5\,000$ of
the $10\,000$ accepted coincidences fall in the $X$ basis.
At $123$ errors in $X$ (a QBER of $2.46\%$), the binomial
tail first falls below $0.05/27$. This suffices to flag L8
even at the most stringent Holm threshold
[Eq.~\eqref{eq:k-definition}]. The critical count changes with
the sample size and calibration.

For an intruder who intercepts $10\%$ of signals and uses $Z$
in $30\%$ of those interventions, the predicted probability of
detection exceeds $99.9\%$ [Eq.~\eqref{eq:l8-power}]. This
bound assumes an exact reference and averages over the random
basis totals. Collecting the sample takes $64.6$ minutes on
average. The cited provisions prescribe none of these numerical
values. The simulation establishes neither a guaranteed alert
time nor conformance with the network interfaces.

A link alarm prompts a diagnostic check. The decision to produce
a key depends on the protocol's parameter estimation and abort
rules, as described in ITU-T X.1711~\cite{itu1711}. The
protocol's security proof bounds correctness and secrecy errors,
accounting for the possibility of abort~\cite{shorpreskill,koashipreskill2003,kraus2005,portmann,tomamichel2012}.
The budget $\alpha$ controls false alarms alone. An intervention can escape the chosen
measurements~\cite{scarani2009,gerhardt2011,xu}. Absence of an
alarm never overrides a required abort.

\subsection{Contribution and scope}

Lo, Chau and Ardehali showed how separate error rates in two
bases reveal information lost in the average for ideal
BB84~\cite{lochau2005}. Fiorini and co-workers estimated the
intercepted fraction from a measured noise baseline and a scalar
QBER~\cite{fiorini2024} and studied detection thresholds in
six-state and BB84 systems~\cite{fiorini2025,fiorini2026}.
Related work examines statistical detection in decoy-state
protocols~\cite{chen2022}, excess noise in continuous-variable
QKD~\cite{gen_lodewyck2007} and the value of retaining more
measurement outcomes~\cite{watanabe2008,winick2018}.

Our contribution is to use the same calibrated response to
predict the probability of detection before acquisition and
to estimate the disturbance from the records afterwards.
Starting with BBM92~\cite{bbm92}, we derive the inverse optical
response for threshold detectors and a Poisson source that
can emit several pairs per gate. Under the assumed intervention,
the two error rates determine the intercepted fraction $f$
and, for $f>0$, the probability $z$ of choosing $Z$. We construct
simultaneous confidence regions and combine established methods
for calibration uncertainty and multiple testing~\cite{bergerboos,holm}
to control false alarms across links.

We show why the same two parameters can be recovered in
prepare-and-measure BB84~\cite{bb84,gisin}. We give a criterion for
deciding which parameters the data can identify. We apply it
to general projective measurements and examine the records
available in E91~\cite{ekert1991},
B92, measurement-device-independent and continuous-variable
QKD. Table~\ref{tab:gen-statistics} specifies the records and
experimental checks for each case. Only BBM92 is simulated here.

This analysis also identifies the data a monitoring system
should retain. For the two basis tests we need the error count
and sample size in each basis, measured on the designated test
data before error correction~\cite{etsi007}. A single pooled
QBER cannot supply these four counts. We propose retaining them
with the link identifier, acquisition interval and calibration
identifier, together with the outcome tables for the joint test.
A node could compute the test results locally. After correcting
for multiple tests across the network, the manager could report
an alarm with the physical link identifier and timestamp
provided for in Table~10 of GS QKD~018~\cite{etsi018}. The
additional records needed for diagnosis could inform the ETSI
work item on QKD system monitoring, GS QKD~023, currently a
draft~\cite{etsi023}.

\section{From an integrity alarm to a diagnosis}
\label{sec:method}
\subsection{The statistical experiment}

Let $s$ label a preparation or measurement setting and $Y$ the
record produced by one trial, including any public announcement
used for selection. The reference $P^0_{\theta}(dy\mid s)$ depends on
calibration parameters $\theta$. For a fixed schedule we condition on
its setting totals. For random settings we may instead test the joint
law of $(s,Y)$, thereby testing their relative frequencies as well.
A continuous record may be partitioned into predeclared cells,
including the tails. A no-click event is an outcome if the unit of
observation is an emitted pulse. If only accepted events are counted,
the object being tested is a conditional law.

Call the retained outcome on an accepted trial its \emph{mark}.
For independent trials with the same success probability $a>0$ and
conditional mark law $P_{\rm acc}$, the probability of the first
success at trial $t$ with mark in $B$ is
$(1-a)^{t-1}aP_{\rm acc}(B)$. Successive waiting times and marks
therefore separate. Stopping at a fixed number of successes preserves
the mark law and permits a separate test of the exposure. With this
design a pure change of yield can escape every test of the accepted
marks. Stopping on the observed error rate requires its own reference
distribution.

\subsection{Controlling false alarms}
\label{sec:three-tests}

For a fixed reference the elementary null $\mathsf H_0$ is that the new records follow the declared sampling law. With $N$ independent categorical
marks of probabilities $p_i^0$, counts $N_i$ are multinomial. We use
the Pearson discrepancy
\begin{equation}
 T=\sum_{i:p_i^0>0}\frac{(N_i-Np_i^0)^2}{Np_i^0}.
 \label{eq:pearson}
\end{equation}
Assign $p=0$ to a positive count in a cell with exactly zero reference probability. For separate settings one can sum the
discrepancies over strata. Generate $R_{\rm MC}$ independent replicas
with the same design and compute
\begin{equation}
 p^\chi=\frac{1+\sum_{b=1}^{R_{\rm MC}}\ind\{T_b\ge T\}}
                    {R_{\rm MC}+1}.
 \label{eq:pmc}
\end{equation}
Exchangeability of the observed statistic and its null replicas
makes the rank test valid, with ties counted conservatively
\cite{phipson}. The same calibration works for a preselected
discrepancy on continuous data if the entire null law can be sampled.
For an error count $D$ out of $n$ independent trials and a predicted
increase, the complementary directional test uses
\begin{equation}
 p^{\rm err}=\Pr\{\mathrm{Bin}(n,q^0)\ge D\}.
 \label{eq:binomial}
\end{equation}
Select the tail before acquisition, or use a two-sided test. For a
missing stratum assign $p=1$ and report the absent information.

\begin{theorem}[False-alarm control]
\label{thm:control}
For each of $m$ predeclared tests let $p_i(\theta)$ be a valid
$p$-value under its true reference parameter. If an independent
calibration yields a confidence set $B_i$ of coverage at least
$1-\delta_i$, define
\begin{equation}
 p_i^*=\min\{1,\ \delta_i+\sup_{\theta\in B_i} p_i(\theta)\}.
 \label{eq:cal-p}
\end{equation}
For an exact reference take a singleton and $\delta_i=0$. Order the
$p_i^*$ increasingly. Reject in sequence while
\begin{equation}
 p_{(k)}^*\le\alpha/(m-k+1),
 \label{eq:holm}
\end{equation}
stopping at the first failure. The probability of any false rejection
is at most $\alpha$, under arbitrary dependence between tests.
\end{theorem}
\emph{Proof.}
For a true null at $\theta_*$ and $\delta_i\le t<1$, the event
$p_i^*\le t$ entails either $\theta_*\notin B_i$ or
$p_i(\theta_*)\le t-\delta_i$. Their probabilities sum to at most
$t$. Smaller $t$ are immediate. For $m_0>0$ true nulls the first false
rejection requires one of their values to be at most $\alpha/m_0$.
A union bound proves the assertion. This combines the nuisance
parameter construction of Berger and Boos~\cite{bergerboos} with
Holm's procedure~\cite{holm}.\proofend

The bound in Eq.~\eqref{eq:cal-p} requires the supremum or a certified
upper bound. A finite grid without error control can underestimate it.
For two exchangeable samples an alternative is to permute calibration
and monitoring labels within each setting, preserving totals. This
tests equality of laws directly. A calibration run can supply that
comparison even when the response to a perturbation is unknown.
Repeated inspections require a temporal policy, for instance levels
$\alpha_b$ for fixed blocks with $\sum_b\alpha_b\le\alpha$.
Calibration must remain valid over those blocks.

Define $F_j$ in Eq.~\eqref{eq:operating-pair} as the rejection of
at least one declared test for link $j$ after multiplicity correction.
For a planned exposure, evaluate the detection probability
under the specified alternative using the same decision rule. In the
two-basis experiment the binomial laws give a direct lower bound
(Appendix~\ref{app:statistics}). The observed $p$-value instead
quantifies how extreme a record is under the reference.
It cannot be converted into detection probability by subtracting
it from unity.

\subsection{Which features of an intrusion can be inferred?}
\label{sec:gen-optical}

For a specified disturbance family with coordinates $\mathbf w$, let
$\mathcal R_\theta(\mathbf w)$ predict the retained probabilities or
moments. The reference corresponds to $\mathbf w=0$. At fixed calibration, a quantity
$g(\mathbf w)$ is identifiable from this record precisely when it is
constant on each set of parameters giving the same response. This
criterion is useful even when there is no unique inverse.

\begin{theorem}[Response rank]
\label{thm:rank}
In each trial, one of $k$ operations is selected
with probabilities $w_i\ge0$, $\sum_i w_i\le1$, independently of the
setting and input. Otherwise the signal follows the reference branch.
Let $\mathbf m$ be a vector of expectations of fixed functions of the
record, stacked over settings. With $\mathbf m^{(i)}$ the response to
operation $i$ alone, define
\begin{align}
 A_{\cdot i}&=\mathbf m^{(i)}-\mathbf m^0,\nonumber\\
 \mathbf m-\mathbf m^0&=A\mathbf w .
 \label{eq:gen-full-response}
\end{align}
The weights are globally identifiable from these expectations exactly
when $A$ has column rank $k$. More generally a linear combination
$\mathbf c^{\mathsf T}\mathbf w$ is globally identifiable exactly when
$\mathbf c$ lies in the row space of $A$.
\end{theorem}
\emph{Proof.}
Conditioning on the operation gives Eq.~\eqref{eq:gen-full-response}.
For $\mathbf c=A^{\mathsf T}\mathbf v$ the desired combination is
$\mathbf v^{\mathsf T}(\mathbf m-\mathbf m^0)$. Otherwise there is
$\mathbf u\in\ker A$ with $\mathbf c^{\mathsf T}\mathbf u\ne0$.
Small opposite displacements along $\mathbf u$ from an interior
point remain physical and give the same response but different
values of the combination. Apply this argument to each coordinate
to obtain the rank criterion.\proofend

The criterion gives a direct test of a proposed reduction of the
record. If a matrix $B$ pools cells, the new response is $BA$.
A scalar strength $f=\sum_i w_i$ survives precisely when the vector
of ones is in the row space of $BA$. When $k=2$, equal nonzero
columns preserve the sum but erase the split. Conversely, every
vector $\mathbf u$ with $\mathbf u^{\mathsf T}A=0$ gives a testable
restriction
$\mathbf u^{\mathsf T}(\mathbf m-\mathbf m^0)=0$
for the entire family. Such contrasts check the model without
first estimating its weights.

The columns can be computed from the instrument or measured by
separate controls. A reference run alone gives only the intercept
$\mathbf m^0$. For a general quantum instrument, with state $\rho_s$,
branch map $\mathcal E_i$ and measurement effects $M_{s,y}$,
the entries for outcome indicators are simply
$\operatorname{Tr}[M_{s,y}\mathcal E_i(\rho_s)]$. This includes
generalised measurements and classical processing. For continuous
outcomes replace the effect by its integral over the selected cell.
A nearly singular response may still yield an impractically wide
confidence region.

Selection illustrates the importance of choosing the record first.
For branch acceptance $a_i$ and conditional error $e_i$, including
$i=0$ with $w_0=1-\sum_{i=1}^k w_i$, one observes
\begin{equation}
 a=\sum_{i=0}^k w_i a_i,\qquad
 ae=\sum_{i=0}^k w_i a_i e_i .
 \label{eq:selection}
\end{equation}
Both are linear in the full weights. Their ratio generally is not.
Recording accepted errors per incident trial and the yield can restore
a lost direction. Several independent operations within one detector
gate instead give a nonlinear response. Global recovery then requires
injectivity on the physical domain. A full-rank Jacobian guarantees
only local recovery at regular interior points.

\subsection{Reporting the uncertainty}
\label{sec:gen-confidence}

For a fixed partition into cells, one can
bound each cell probability by exact binomial limits conditional
on the setting total. Divide the noncoverage budget across cells
and tails. The resulting simultaneous bounds require no independence
between cells. For the affine response, imposing these inequalities
and the simplex constraints gives a polytope. Linear optimisation
then bounds each identifiable combination, or shows how widely a
partially identified one can vary.

More generally, suppose the monitoring data give a simultaneous region $C$ for the
observables with coverage $1-\gamma$ or greater and the calibration
gives $B$ with coverage at least $1-\delta$. For physical domain
$\mathcal W$, report
\begin{equation}
 \mathcal W_C=\{\mathbf w\in\mathcal W:\ \exists\theta\in B, \mathcal R_\theta(\mathbf w)\in C\}.
 \label{eq:joint-region}
\end{equation}
Whenever both input regions cover, the true parameter belongs to
$\mathcal W_C$. Thus the coverage is at least $1-\gamma-\delta$
under the stated response family, including when several weights are
indistinguishable. Project this set onto the quantity of interest.
An empty set signals disagreement with the entire family at that
level. A nonempty set need not single out a mechanism. These coverage
statements concern repetitions of the whole experiment. Reporting
fits only after an alarm does not give the same coverage conditional
on selection. A separate confirmation block can be reserved for
that purpose.

For a new protocol, one can now design a test before building a
simulator. Choose the unit of observation, calculate the independent
response columns, and reserve further observables to challenge the
fit. Table~\ref{tab:gen-statistics} compares the resulting designs.

\begin{table*}[t]
\caption{Design of a calibrated integrity experiment. Each row specifies the record to preserve before compression, the information available under the stated model, and a way to challenge the inference. The CV rows refer to the instrument on the channel. Only BBM92 is simulated.}
\label{tab:gen-statistics}
\centering\small
\setlength{\tabcolsep}{3.5pt}
\renewcommand{\arraystretch}{1.19}
\begin{tabular}{@{}p{.14\textwidth}p{.29\textwidth}p{.25\textwidth}p{.26\textwidth}@{}}
\toprule
\raggedright\bfseries Experiment & \raggedright\bfseries Retained record & \raggedright\bfseries Reconstructed quantity & \raggedright\bfseries Experimental check \tabularnewline
\midrule
\raggedright BBM92 &
\raggedright Two coincidence tables, double clicks and gate exposure &
\raggedright Two pair contractions after optical inversion &
\raggedright Vary brightness at fixed disturbance and compare corrected estimates \tabularnewline
\raggedright BB84 &
\raggedright Preparation labels, bases, detections and losses, resolved by intensity if used &
\raggedright Two contractions in the effective qubit sector &
\raggedright Vary basis bias at fixed strength and compare the normalised sum \tabularnewline
\raggedright Other bases &
\raggedright Symbol tables by setting, cross settings for calibration &
\raggedright Weights with independent responses &
\raggedright Vary the relative angle or reserve a third axis \tabularnewline
\raggedright E91 &
\raggedright Four setting tables with setting totals and rejected events &
\raggedright Two correlation columns in a fixed frame &
\raggedright Check column directions at fixed Bell statistic for a symmetric reference \tabularnewline
\raggedright B92 &
\raggedright Correct, wrong, inconclusive and missing results by input &
\raggedright Two directed odds for the aligned receiver &
\raggedright Compare with the unsifted projective probabilities \tabularnewline
\raggedright MDI-QKD &
\raggedright Intensity pairs, preparation labels, Bell outcomes and failures &
\raggedright Single-photon parity products, or one arm if the other is fixed &
\raggedright Stabilise one arm and monitor yields independently of parity \tabularnewline
\raggedright CV, homodyne &
\raggedright Modulations, quadrature settings, outputs and calibrated gain &
\raggedright Two covariance losses &
\raggedright Predict residual variances from the covariances \tabularnewline
\raggedright CV, heterodyne &
\raggedright Same record with shot-noise calibration &
\raggedright One fraction from excess noise &
\raggedright Check covariance preservation and equal noise increments \tabularnewline
\bottomrule
\end{tabular}
\end{table*}

\section{The two contrasts in BBM92}
\label{sec:discovery}
\subsection{From coincidences to two components}

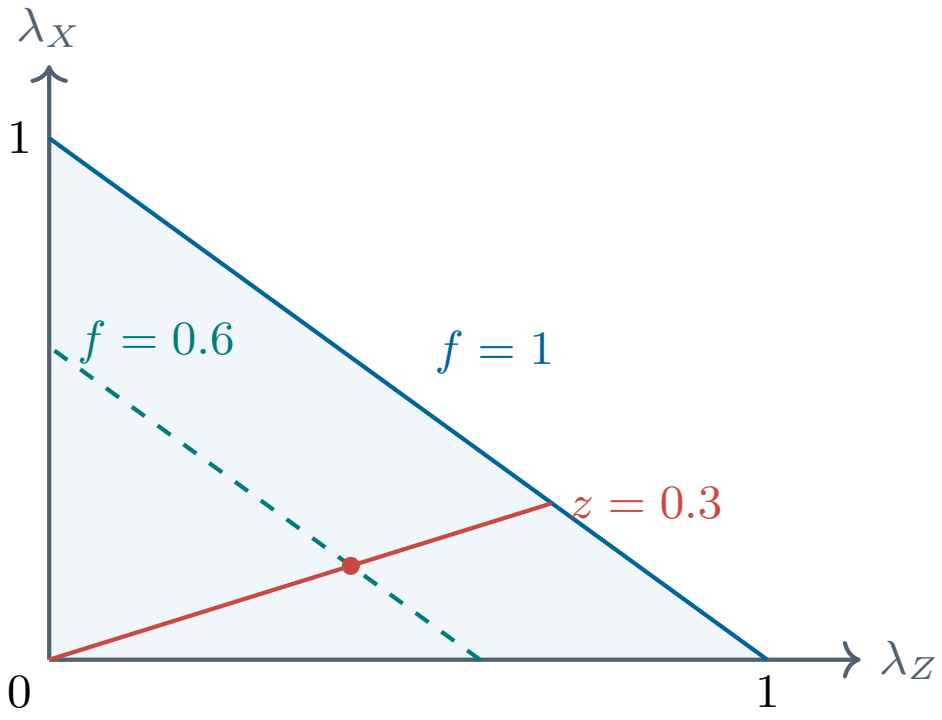
\begin{figure}[tb]
\centering
\begin{tikzpicture}[x=4.75cm,y=3.45cm,font=\small]
\fill[UPMBlue!6] (0,0)--(1,0)--(0,1)--cycle;
\draw[->,thick,Slate] (0,0)--(1.13,0) node[right] {$\lambda_Z$};
\draw[->,thick,Slate] (0,0)--(0,1.14) node[above] {$\lambda_X$};
\draw[thick,UPMBlue] (1,0)--(0,1);
\draw[Teal,dashed,thick] (.6,0)--(0,.6);
\draw[Coral,thick] (0,0)--(.7,.3);
\fill[Coral] (.42,.18) circle (1.7pt);
\node[right,Coral,font=\small] at (.7,.30) {$z=0.3$};
\node[right,Teal,font=\small] at (.015,.61) {$f=0.6$};
\node[UPMBlue,font=\small] at (.62,.59) {$f=1$};
\node[below left] at (0,0) {$0$};
\node[below] at (1,0) {$1$};\node[left] at (0,1) {$1$};
\end{tikzpicture}
\caption{Geometry of two independent contractions. The dashed segment
has constant strength. Every point on the red ray has the same
bias except the origin, where bias is undefined. The intersection
represents $(\lambda_Z,\lambda_X)=(0.42,0.18)$.}
\label{fig:triangle}
\end{figure}

The origin of the reconstruction is easiest to see by following a
single photon pair through the experiment. In the $\Phi^+$ convention
the reference state used here for BBM92~\cite{bbm92,victorTFM} is
\begin{align}
 |\Phi^+\rangle&=(|00\rangle+|11\rangle)/\sqrt2,\nonumber\\
 \rho_V&=V|\Phi^+\rangle\langle\Phi^+|+(1-V)I_4/4 .
 \label{eq:bell}
\end{align}
Alice and Bob independently choose the computational basis $Z$
or the basis $X$ with states $|\pm\rangle=(|0\rangle\pm
|1\rangle)/\sqrt2$. Their ideal
same-basis correlations are both $V>0$. On Bob's path, with
probability $f$ per pair an instrument measures and resends an
eigenstate in the measured basis. It chooses $Z$ with conditional
probability $z$ and $X$ otherwise. It preserves photon number and
introduces no additional loss. A $Z$ measurement preserves the
$ZZ$ correlation and erases the $XX$ correlation. The reverse holds
for $X$. Index each component by the correlation it reduces,
\begin{align}
 \lambda_Z&=f(1-z),&\lambda_X&=fz,\label{eq:components}\\
 \gamma_Z&=V(1-\lambda_Z),&\gamma_X&=V(1-\lambda_X).
 \label{eq:pair-contrast}
\end{align}
Thus the physical domain is the triangle
\begin{equation}
 \Delta=\{(\lambda_Z,\lambda_X)\ge0:\ \lambda_Z+\lambda_X\le1\}.
 \label{eq:gen-simplex}
\end{equation}
On the two axes of this triangle just one of the observed bases is
affected. Throughout its interior the sum measures strength and the
direction measures preference (Fig.~\ref{fig:triangle}).

For a transparent, single-pair measurement the QBER is
$q_\nu=(1-\gamma_\nu)/2$ and $q_0=(1-V)/2$. With
$\Delta q_\nu=q_\nu-q_0$ it follows at once that
\begin{equation}
 \boxed{f=\frac{2(\Delta q_Z+\Delta q_X)}{1-2q_0},\qquad
 z=\frac{\Delta q_X}{\Delta q_Z+\Delta q_X}.}
 \label{eq:gen-qubit-symmetric}
\end{equation}
Here and below a conditional bias requires $f>0$. At equal basis
weights the pooled excess is $Vf/4$. The split of the excess between
the two bases carries all the information about $z$ in this model.
The optical experiment raises a further question. Does the split
survive when several pairs can contribute to one coincidence?

\subsection{What the detectors preserve}

On link $j$ let $N_{j,\nu;rs}$ count the accepted same-basis
events with outcomes $r,s\in\{0,1\}$, summed over stationary
blocks. The measured quantities are
\begin{align}
 n_{j,\nu}&=\sum_{r,s}N_{j,\nu;rs},&
 D_{j,\nu}&=N_{j,\nu;01}+N_{j,\nu;10},\nonumber\\
 \widehat q_{j,\nu}&=D_{j,\nu}/n_{j,\nu},&
 \widehat\Gamma_{j,\nu}&=1-2\widehat q_{j,\nu}.
 \label{eq:counts}
\end{align}
These are gate statistics. We assume independent distinguishable
pairs of Poisson mean $\mu$ per gate, independent intervention on
each pair, symmetric threshold detectors in each receiver,
independent Poisson background and independent fair randomisation
of double clicks. These source and receiver assumptions specify
one optical model~\cite{mafunglo2007,zhong2022}.

\begin{proposition}[Optical inversion]
\label{prop:optical}
Write $\eta_A,\eta_{Bj}$ for effective detection probabilities,
$u_j=\mu\eta_A\eta_{Bj}/4$ and $\kappa_j=u_j V>0$.
With $K_j>0$ fixed by the coincidence law in
Appendix~\ref{app:optics}, the detected correlations satisfy
\begin{align}
 \Gamma_{j,\nu}&=K_j\sinh[u_j\gamma_\nu],\label{eq:response}\\
 q_{j,\nu}&=g_j(\lambda_\nu)
 =\tfrac12\{1-K_j\sinh[\kappa_j(1-\lambda_\nu)]\}.
 \label{eq:g-recall}
\end{align}
Each component is uniquely determined by the corresponding
population error rate,
\begin{equation}
 \lambda_\nu=h_j(q_{j,\nu})=1-
 \frac{1}{\kappa_j}\arsinh\!\left(\frac{1-2q_{j,\nu}}{K_j}\right).
 \label{eq:inverse}
\end{equation}
\end{proposition}
\emph{Proof.}
In the signed coincidence count the equal and unequal terms occur
with opposite signs. The Poisson no-click probabilities give two
exponentials with arguments differing by $2u_j\gamma_\nu$.
Their difference gives the hyperbolic sine. The total coincidence
probability is independent of the two components. The calculation
in Appendix~\ref{app:optics} gives the normalisation. Since
$g'_j(\lambda)=K_j\kappa_j\cosh[\kappa_j(1-\lambda)]/2>0$,
inversion is unique.\proofend

The reference contrast is now $1-2q_j^0=K_j\sinh\kappa_j$.
In particular, replacing $V$ by the measured reference contrast
in the physical source model would generally be incorrect.
At small $\kappa_j$, however, the ratio
$\Gamma_{j,\nu}/\Gamma^0_j$ approaches $1-\lambda_\nu$.
Equation~\eqref{eq:gen-qubit-symmetric} then reappears to leading
order with the \emph{detected} baseline. Appendix~\ref{app:expansion}
separates this limit from weak intervention at fixed brightness.

\subsection{An experimental test of the optical law}

At each of two source brightnesses, calibrate the visibility,
efficiencies, timing acceptance, background, double-click rule and
path loss independently. Reserve fresh reference blocks and introduce
the same randomised measurement and preparation operation in
interleaved validation blocks. Blind the analysis to the programmed
fractions. For each block design, compare the eight accepted counts
with the reference distribution and test for excess errors in each
basis. Keep gate totals and double clicks for a separate check of the
model. Include any formal additional tests in the declared family.

The fitted $(f,z)$ should agree across brightnesses after applying
Eq.~\eqref{eq:inverse} even if the raw QBERs differ. A change in the
yield at fixed brightness tests the loss-preserving assumption.
Appendix~\ref{app:statistics} gives the likelihood, detection power
and confidence construction. This experiment separates the optical
conversion from a simpler fact about the two axes, which we can test
by changing the source altogether.

\section{From BB84 to general projective measurements}
\label{sec:gen-projective}
\subsection{Replacing the source}

In a BB84 run Alice chooses $a=0,1$ and prepares the corresponding
eigenstate of $Z$ or $X$~\cite{bb84}. Bob measures in a randomly
chosen basis. For a common setting $\nu$, let $A_\nu$ denote the
sign $(-1)^a$ stored in Alice's preparation register. The state just
before the added operation can be entirely classical on Alice's side,
\begin{equation}
 \rho_\nu^0=\sum_a p(a|\nu)|a\rangle\langle a|\otimes\rho^0_{a,\nu}.
 \label{eq:gen-cq-state}
\end{equation}
Denote the two rank-one dephasings by $\mathcal D_Z,\mathcal D_X$.
The same partial measurement and resend operation as in BBM92 is
\begin{equation}
 \mathcal E_{f,z}=(1-f)\mathcal I+fz\mathcal D_Z+f(1-z)\mathcal D_X.
 \label{eq:gen-channel}
\end{equation}
Each dephasing fixes its own Pauli observable and annihilates the
other. Consequently
\begin{align}
 \mathcal E_{f,z}^*(\sigma_\nu)&=(1-\lambda_\nu)\sigma_\nu,
 \label{eq:gen-heisenberg}\\
 \langle A_\nu\otimes\sigma_\nu\rangle
 &=(1-\lambda_\nu)\langle A_\nu\otimes\sigma_\nu\rangle_0 .
 \label{eq:gen-state-independent}
\end{align}
The second line holds equally for Alice's observable on an entangled
pair. Thus the same two contractions can be recovered in a
prepare-and-measure experiment without representing it by an
entangled source. For possibly unequal baseline QBERs the result is
\begin{equation}
 \lambda_\nu=\frac{2(q_\nu-q_\nu^0)}{1-2q_\nu^0},
 \qquad q_\nu^0\ne\tfrac12 .
 \label{eq:gen-qubit-normalisation}
\end{equation}
Here $q_\nu$ is the error probability of the effective qubit
measurement. The distinction from a gate QBER is essential.

\emph{BB84 experiment.} Use a random parameter-estimation sample,
keeping the transmitted bit, setting pair, detection status and
outcome. Independently determine the two baseline contrasts, with
the same randomisation and sifting as the monitoring run. For weak
coherent pulses retain intensity labels and bounds on the
single-photon statistics or use a validated optical response.
Effective qubit detection alone does not establish how a perturbation
acts in each optical sector~\cite{beaudry2008,fung2009,zhang2021}.
At fixed $f$, vary $z$. The two normalised excesses in
Eq.~\eqref{eq:gen-qubit-normalisation} should change in opposite
directions with constant sum. Repeat the test with unequal baseline
contrasts. The unnormalised sum need no longer be invariant.

\subsection{Two projective bases in any finite dimension}
\label{sec:gen-endpoint}

Let $P_{\nu a}=|a_\nu\rangle\langle a_\nu|$ be Bob's rank-one
projectors for two bases in dimension $d$. Write
$\bar Z=X,\bar X=Z$ and use
\begin{equation}
 \mathcal D_\nu(\rho)=\sum_a P_{\nu a}\rho P_{\nu a}.
 \label{eq:gen-pinching}
\end{equation}
After the agreed relabelling, Alice's effects $A_{\nu a}$ read a
preparation register or measure her subsystem. Define the mismatch
effect and the two calibration endpoints by
\begin{align}
 F_\nu&=I-\sum_a A_{\nu a}\otimes P_{\nu a},\label{eq:gen-error-effect}\\
 q_\nu^0&=\operatorname{Tr}(F_\nu\rho_\nu^0),\nonumber\\
 r_\nu&=\operatorname{Tr}\!\left[F_\nu
 (\mathcal I_A\otimes\mathcal D_{\bar\nu})(\rho_\nu^0)\right].
 \label{eq:gen-endpoints}
\end{align}

\begin{theorem}[Two bases]
\label{thm:gen-two-bases}
Suppose Eq.~\eqref{eq:gen-channel} acts once per effective signal,
with fixed weights for both settings. For the projective probabilities
defined above, the two mismatches identify both components on
$\Delta$ if and only if $s_\nu=r_\nu-q_\nu^0\ne0$ for both settings.
In that case
\begin{align}
 q_\nu&=q_\nu^0+s_\nu\lambda_\nu,\label{eq:gen-affine-errors}\\
 L_\nu&=\frac{q_\nu-q_\nu^0}{r_\nu-q_\nu^0}=\lambda_\nu,
 \label{eq:gen-normalised-excess}
\end{align}
and
\begin{equation}
 \boxed{f=L_Z+L_X,\qquad z=\frac{L_X}{L_Z+L_X}\quad(f>0).}
 \label{eq:gen-master-fz}
\end{equation}
\end{theorem}
\emph{Proof.}
Since $\mathcal D_\nu^*(P_{\nu a})=P_{\nu a}$, the branch with
the same basis leaves the error effect invariant. The reference
and that branch have combined weight $1-\lambda_\nu$ and error
$q_\nu^0$. The remaining branch has weight $\lambda_\nu$ and error
$r_\nu$. The resulting response is diagonal in the component
coordinates. Its rank is two precisely under the stated condition
by Theorem~\ref{thm:rank}.\proofend

The sensitivity can be negative for an imperfect reference. Its
magnitude controls precision. With fixed endpoints and $n_\nu$
independent trials, the unconstrained inverse has variance
$q_\nu(1-q_\nu)/(n_\nu s_\nu^2)$. The theorem also explains
the role of projectivity. For higher-rank projectors a L\"uders
operation preserves the same effects but may preserve coherence
within a subspace. A different preparation rule must be specified
and checked separately. No Clifford restriction on the projectors
enters the argument.

\subsection{Several bases and the effect of geometry}

Suppose the instrument can choose any of $k$ rank-one bases.
For each monitored setting $i$ and dephasing branch $j$, let $r_{ij}$
be the mismatch probability after that operation alone. With
$w_j$ the branch probabilities, the response of the mismatches is
\begin{equation}
 q_i-q_i^0=\sum_j (r_{ij}-q_i^0)w_j,\qquad r_{ii}=q_i^0.
 \label{eq:k-projective}
\end{equation}
This matrix has zero diagonal. For ideal eigenstate preparations
with label probabilities $\pi_{ia}$ and ideal transmission, the
probability of recovering symbol $a$ after measurement in $j$
is a sum of products of two transition probabilities. Thus
\begin{equation}
 r_{ij}=1-\sum_a\pi_{ia}\sum_b|\langle a_i|b_j\rangle|^4.
 \label{eq:geometry}
\end{equation}
The first squared overlap gives the intermediate result $b$,
the second the return to $a$. Equations~\eqref{eq:k-projective}
and~\eqref{eq:geometry} give a rank test based on geometry alone
in this ideal setting. For a general reference use the calibrated
endpoints. If the mismatch matrix lacks rank, the full symbol
tables may supply the missing information.

\label{sec:gen-mub}

For mutually unbiased bases,
$|\langle a_Z|b_X\rangle|^2=1/d$. Hence
\begin{equation}
 \mathcal D_X^*(P_{Za})=\sum_b
 |\langle a_Z|b_X\rangle|^2P_{Xb}=I_d/d.
 \label{eq:gen-mub-projector}
\end{equation}
Both opposite-basis endpoints are $q_{\rm rnd}=1-1/d$ irrespective
of the source. Only the baseline errors must be measured to determine
the two slopes in this effective description. For unequal overlaps
one needs more information. For qubit axes separated by $\phi$ with
isotropic contrast $V$, both sensitivities are $V\sin^2\phi/2$.
Appendix~\ref{app:projective} derives the anisotropic result using
cross-setting correlations. Varying the angle therefore tests both
the predicted slope and the loss of precision near coincident axes.

\begin{corollary}[Several bases]
\label{cor:mub}
Suppose $k\ge2$ pairwise mutually unbiased rank-one bases are
monitored, and the operations are dephasings in those bases with
weights $w_i$ and total $f=\sum_i w_i$. For informative baselines,
\begin{align}
 L_i&=\frac{q_i-q_i^0}{1-1/d-q_i^0}=f-w_i,\nonumber\\
 f&=\frac{\sum_i L_i}{k-1},\qquad w_i=f-L_i .
 \label{eq:many}
\end{align}
\end{corollary}
\emph{Proof.} Every branch except $i$ and the identity contributes
the same random endpoint to setting $i$. Their combined weight is
$f-w_i$. Each weight occurs $k-1$ times in the sum.\proofend

This gives two distinct uses for a third axis. For a six-state
experiment with three possible interventions, keep the three
matched tables and recover $w_Z,w_X,w_Y$ using Eq.~\eqref{eq:many}.
For the original two branches, reserve $Y$ as a prediction. With
$R_\nu=C_{\nu\nu}/C_{\nu\nu}^0$ the ratio of matched correlations,
the prediction is $R_Y=R_Z+R_X-1$. One can test it in a fresh random
subset after fitting the other two axes.

Even a successful third-axis check leaves an ambiguity of principle.
On qubits $\mathcal D_\nu(\rho)=(\rho+\sigma_\nu\rho\sigma_\nu)/2$.
A random Pauli operation therefore implements the very same reduced
channel as Eq.~\eqref{eq:gen-channel}. The inverse recovers
coordinates of that channel family. No experiment on the users'
systems distinguishes two implementations with identical reduced
maps. Appendix~\ref{app:projective} distinguishes this ambiguity
from the loss of information caused by recording too few axes.

\section{Reconstructing the response from discrete outcomes}
\label{sec:gen-protocol-adaptations}

In BB84 and BBM92 the two components of
Theorem~\ref{thm:gen-two-bases} can be read from two matched
settings. Consider three changes to this experiment. Rotating
the analysers mixes the two correlations. Selecting conclusive
events changes the denominator of each error rate. Bringing two
signals to a relay combines two channel responses in one record.
In each case we first identify the observable to compare with
calibration, then ask which parameters survive the measurement.
Appendix~\ref{app:discrete-response} gives the derivations.

\subsection{E91 with calibrated Bell settings}
\label{sec:gen-e91}

Use the Clauser--Horne--Shimony--Holt (CHSH) settings of an E91 experiment
\cite{ekert1991,gen_chsh1969},
\begin{equation}
 A_0=Z,\quad A_1=X,\quad
 B_j=\frac{Z+(-1)^jX}{\sqrt{2}},
 \label{eq:gen-e91-settings}
\end{equation}
where $j=0,1$ and $Z,X$ denote Pauli operators. For $E_{ij}=\langle
A_i\otimes B_j\rangle$ form the two columns
\begin{equation}
 (\mathbf c_Z)_i=\frac{E_{i0}+E_{i1}}{\sqrt2},\qquad
 (\mathbf c_X)_i=\frac{E_{i0}-E_{i1}}{\sqrt2}.
 \label{eq:bell-columns}
\end{equation}
The entries are the correlations of each Alice setting with
the specified axis on Bob's side. The same relabelling of outcomes and the
same underlying ensemble must apply to all four setting pairs.
In particular, setting-dependent optical selection must be
accounted for before forming these combinations.

\begin{proposition}[Bell settings]
\label{prop:bell-columns}
For the two-axis channel on Bob's qubit, the four correlators
identify both components on $\Delta$ if and only if
$\|\mathbf c_\nu^0\|>0$ for both axes. In that case
\begin{equation}
 \lambda_\nu=1-
 \frac{(\mathbf c_\nu^0)^{\mathsf T}\mathbf c_\nu}
      {\|\mathbf c_\nu^0\|^2}.
 \label{eq:bell-projection}
\end{equation}
\end{proposition}

Indeed, linearity and the action of dephasing on each Pauli
operator give $\mathbf c_\nu=(1-\lambda_\nu)\mathbf c_\nu^0$.
Projection onto the reference column gives the inverse. A zero
column carries no information about its contraction. This criterion
also covers an instrument in which a diagonal correlation vanishes
but the corresponding cross correlation survives.

For equal diagonal reference contrasts $V\ne0$, compression to
the usual Bell statistic gives
\begin{equation}
 S=E_{00}+E_{01}+E_{10}-E_{11}
   =\sqrt2 V(2-f).
 \label{eq:gen-e91-strength}
\end{equation}
Thus a change of $z$ at fixed $f$ disappears from $S$.

\emph{Experimental test.} Randomise the four setting pairs and
retain the complete binary tables, trial totals and rejected
events. Test those tables against the independent reference.
In a validation run with a controlled change of $z$ at fixed $f$,
compare the two inferred contractions even when $S$ stays fixed.
A component of $\mathbf c_\nu$ perpendicular to
$\mathbf c_\nu^0$ is a further test of the assumed axes. Evaluate
its uncertainty jointly with the fitted contractions. This
diagnosis relies on trusted settings. Device-independent security
uses different assumptions \cite{acin2007,arnonfriedman2018}.

\subsection{B92 with conclusive and inconclusive outcomes}
\label{sec:gen-b92}

Let Alice send $|0\rangle$ or $|+\rangle$ in B92
\cite{gen_bennett1992}. Bob chooses $Z$ or $X$ with equal
probability. Outcomes $|1\rangle$ and $|-\rangle$ identify bits
$1$ and $0$, respectively, by exclusion. For each preparation
$a=0,1$, let $\varepsilon_a$ be the probability of a wrong bit
conditional on a conclusive result. Define the odds
$O_a=\varepsilon_a/(1-\varepsilon_a)$ and write
$\nu(0)=Z$, $\nu(1)=X$.

\begin{proposition}[B92 odds]
\label{prop:b92-odds}
Suppose the two reference Bloch vectors lie along the intended
positive axes with contrasts $v_Z,v_X>0$ and loss is a common
scalar factor. Under the two-axis channel,
\begin{equation}
 O_a=1-v_{\nu(a)}(1-\lambda_{\nu(a)}),\qquad
 \lambda_{\nu(a)}=\frac{O_a-O_a^0}{1-O_a^0}.
 \label{eq:b92-odds}
\end{equation}
\end{proposition}

The correct conclusive probability per detected signal is $1/4$.
The wrong conclusive probability is
$[1-v_{\nu(a)}(1-\lambda_{\nu(a)})]/4$.
Dividing the wrong probability by the correct one removes the
common loss and the changing conclusive fraction. For unit reference contrasts and equal priors,
the pooled error rate is $f/(2+f)$, independent of $z$. Keeping
the preparation label restores the second coordinate.

\emph{Experimental test.} On a parameter-estimation sample,
tabulate correct, wrong, inconclusive and missing results by
preparation and receiver setting. Include the latter two outcomes
in the reference test. Compare the odds inverse with the estimate
from all detected outcomes in the corresponding projective
setting, Eq.~\eqref{eq:gen-b92-projective-inverse}. Both estimates
use the same trials. Test their agreement with a joint multinomial
model or use separate validation blocks. A change in the correct
conclusive probability per detected signal calls the assumed
response into question, even if the two conditional errors fit.

\subsection{MDI-QKD with a common relay}
\label{sec:gen-mdi}

In measurement-device-independent QKD (MDI-QKD), two transmitters send signals to a common relay. The natural analogue of the qubit
correlation is the corrected parity of a pair of single photons
\cite{gen_lo2012}. Write $Y_{11}^{\nu}$ for the probability of
success in this photon-number sector and $T_{11}^{\nu}$ for the
probability of a successful but incorrect parity. In each common
basis with $Y_{11}^{\nu}>0$ define
\begin{equation}
 C_\nu=1-2T_{11}^{\nu}/Y_{11}^{\nu},\qquad
 R_\nu=C_\nu/C_\nu^0,\quad C_\nu^0\ne0.
 \label{eq:gen-mdi-contrasts}
\end{equation}

\begin{proposition}[Relay parity]
\label{prop:mdi-products}
Suppose the input bits are independent and balanced, their
reference Bloch vectors are antipodal along the selected axis,
and the two arms independently undergo the stated two-axis
channel with possibly different parameters. For a fixed relay
measurement on the two qubits and fixed parity corrections,
\begin{equation}
 R_\nu=(1-\lambda_{A,\nu})(1-\lambda_{B,\nu}).
 \label{eq:gen-mdi-products}
\end{equation}
If arm $B$ stays at reference, $\lambda_{A,\nu}=1-R_\nu$.
With both arms unknown, the two ratios generally determine
only the products.
\end{proposition}

Averaging over the prepared bits leaves the maximally mixed
two-qubit state in every branch, so the mean success probability
is fixed. Weighting by the product of the bits instead selects
the tensor product of the two Pauli components. Each supplies
one contraction. This explains both the factorisation and the
ambiguity under interchange of the arms. The fixed relay response
is an assumption for physical diagnosis. MDI security allows
an untrusted relay.

\emph{Experimental test.} Interleave intensity pairs and bases,
record emitted trials, Bell labels, corrected errors and failed
announcements, and test the resulting frequencies against
calibration. In a separate validation block, hold one arm fixed,
apply a calibrated dephasing to the other, and check that the
affected parity contracts while the single-photon yield
remains consistent with its reference. For decoy sources, project
the joint confidence region for yields and error yields through
Eq.~\eqref{eq:gen-mdi-contrasts}. If zero yield remains admissible,
the data alone cannot guarantee an informative parity estimate.
When both arms can vary, report the joint region for $(R_Z,R_X)$
unless an independent constraint justifies arm-specific estimates.

\section{Continuous variables and the choice of monitoring statistics}
\label{sec:gen-cv}

The relay example illustrates how a measurement can retain a
product while losing its factors. With continuous data another
choice arises even before inversion. A continuous-variable (CV)
link can exhibit a loss of input--output
covariance at nearly constant output variance, or a rise in noise
at constant covariance.
We examine both signatures with Gaussian-modulated coherent states
and two calibrated
measure-and-prepare operations. In both experiments Bob can use the
same homodyne receiver. The labels homodyne and heterodyne below
refer to the intervening measurement.

\subsection{The reference and the recorded data}
\label{subsec:gen-cv-observables}

Alice prepares coherent states with independent quadrature means
$U_x,U_p\sim\mathcal N(0,V_{\!M})$, $V_{\!M}>0$. We use
$[\widehat x,\widehat p]=2i$, so the vacuum variance is one.
Bob chooses $j=x,p$ independently and measures $Y_j$. For an aligned
phase-insensitive Gaussian attenuator with $0<T_0\leq1$ and
input-referred excess noise $\xi_0$, ideal homodyne detection gives
\begin{align}
 C^0&=\operatorname{Cov}_0(U_j,Y_j)=\sqrt{T_0}\,V_{\!M},
 \nonumber\\
 \sigma_0^2&=\operatorname{Var}_0(Y_j-\sqrt{T_0}U_j)=1+T_0\xi_0 .
 \label{eq:gen-cv-reference}
\end{align}
In the monitoring block record each modulation pair, receiver setting
and outcome. Retain the means, output variances $W_j$, covariances
$C_j=\operatorname{Cov}(U_j,Y_j)$ and cross-quadrature covariances.
Two dimensionless changes relative to the reference are
\begin{align}
 r_j&=1-C_j/C^0, \label{eq:gen-cv-r}\\
 d_j&=\frac{\operatorname{Var}(Y_j-\sqrt{T_0}U_j)-\sigma_0^2}{T_0}.
 \label{eq:gen-cv-residual-reference}
\end{align}
Using the calibrated gain in $d_j$ preserves linearity in the branch
weights for the centred models below.

\subsection{Which parameters do the moments determine?}
\label{subsec:gen-cv-hom-ir}

\begin{theorem}[CV moments]
\label{thm:cv-response}
The added operation precedes the calibrated channel. Independently
of the modulation and receiver setting, a pulse passes unchanged with
probability $1-f$. With probabilities $w_x=fz$ and $w_p=f(1-z)$ a
homodyne instrument measures $x$ or $p$ and prepares a state centred
on the measured value in that quadrature and on zero in the other.
Its variances in this order are $s,s^{-1}$, with $0<s<\infty$.
Then $r_x=w_p$ and $r_p=w_x$, giving
\begin{equation}
 \boxed{f=r_x+r_p,\qquad z=\frac{r_p}{r_x+r_p}\quad(f>0).}
 \label{eq:gen-cv-fz-covariance}
\end{equation}
For known $s$, write $h=V_{\!M}+s^{-1}-1$. The residual response is
\begin{equation}
 \begin{pmatrix}d_x\\d_p\end{pmatrix}
 =\begin{pmatrix}s&h\\h&s\end{pmatrix}
 \begin{pmatrix}w_x\\w_p\end{pmatrix}.
 \label{eq:gen-cv-noise-response}
\end{equation}
The map from weights to residuals is injective on the physical
triangle if and only if $s\ne h$.
\end{theorem}

\emph{Proof.}
Measuring and resending $x$ at unit gain preserves its covariance
with $U_x$ and removes the covariance in $p$. In $x$ the measurement
noise replaces the original vacuum fluctuation and preparation adds
$s$. In $p$ the residual contains the missing modulation and the
prepared fluctuation, a change of $V_{\!M}+s^{-1}-1$ relative to
vacuum. Interchanging $x,p$ gives the other column. All branch means
vanish after modulation averaging. The residual matrix has eigenvalues
$s+h>0$ and $s-h$.\proofend

The covariance inverse thus survives even when the residuals determine
only $f$. The measured residuals supply a check on the model by
comparison with the values predicted from the covariances. Their
sampling errors may be correlated when both use the same block.

\emph{Heterodyne and coherent resend.}
\label{subsec:gen-cv-het-ir}
A different instrument measures both quadratures and resends a coherent
state with both measured means at unit gain. It preserves both
covariances. For interception probability $f$ the two residuals satisfy
$d_x=d_p=2f$~\cite{gen_lodewyck2007}. Here the regression gain is
unchanged, so the common input-referred excess noise $\xi$ gives
\begin{equation}
 \boxed{f=(\xi-\xi_0)/2.}
 \label{eq:gen-cv-heterodyne-f}
\end{equation}
There is no choice of quadrature to infer. A monitor sensitive only
to $r_x,r_p$ would miss this change at the level of population moments.

\subsection{Experimental test and interpretation}

Calibrate the phase reference, shot-noise scale, gain, receiver
efficiency and electronics on independent blocks. Before acquisition
fix the block size and a partition of the joint modulation and output
space for each setting. Include tail, saturation and discarded-event
categories. Under independent, identically distributed trials within
each setting, their counts conditional on the setting totals have a
multinomial law. This supplies a finite-sample reference test even
when the monitored quadratures have unbounded support. Calibration
uncertainty must enter the reference test. The ideal moment formulas
require uncensored linear data or a justified receiver correction.

The same partition supports the construction in Eq.~\eqref{eq:joint-region} without assuming
Gaussian sampling errors for the moments. For a setting $j$ and
cell $b$, let $P_{jb}^0$ be the reference probability and $P_{jb}^{(i)}$
the probability under operation $i$ alone, including the receiver
response. Independence of the branch choice gives
\begin{equation}
 P_{jb}(\mathbf w)=P_{jb}^0+
 \sum_i w_i\bigl(P_{jb}^{(i)}-P_{jb}^0\bigr).
 \label{eq:cv-cell-response}
\end{equation}
Use simultaneous cell intervals to constrain the weights and include
uncertainty in the calibration as in Sec.~\ref{sec:gen-confidence}. A coarse partition
can erase the rank of the response, so check the columns in
Eq.~\eqref{eq:cv-cell-response} before choosing the bins. Direct
confidence bounds on unbounded moments require separate tail
assumptions or a justified sampling law.

\emph{Experimental test.} Randomise the insertion of the two
instruments in separate blocks and withhold the branch labels from
the analysis. For homodyne resend, vary the quadrature bias at fixed
$f$. The covariance losses must redistribute at constant sum and
the two residuals must follow Eq.~\eqref{eq:gen-cv-noise-response}.
For heterodyne resend, varying $f$ should change both residuals
equally while preserving both covariances. Compare the programmed
fractions with the reconstructed confidence regions.
Appendix~\ref{app:cv} derives the likelihoods and the effect of
fitting the gain on the monitored block.

\subsection{Relation to secret-key estimation}
The diagnostic fit concerns one family of operations. This is
where the questions of integrity and privacy part company. For the privacy
calculation, let $\mathcal C_{\rm PE}$ contain all physical quantum
covariance matrices $\gamma$ compatible with parameter estimation
and the trusted devices. For Gaussian modulation, ideal
Gaussian measurement $m$, collective attacks with an i.i.d.\ state and achieved reverse-reconciliation efficiency
$\beta$, a conservative asymptotic rate per retained mode is
\begin{equation}
 K_{\rm RR,\infty}^{L}=
 \left[\inf_{\gamma\in\mathcal C_{\rm PE}}
 \left\{\beta I_G^{(m)}(\gamma)-\chi_G^{(m)}(\gamma)\right\}\right]_+ .
 \label{eq:gen-cv-final-rate}
\end{equation}
Here $[u]_+=\max(0,u)$, $I_G$ lower-bounds the classical mutual
information, and the Gaussian Holevo quantity $\chi_G$ bounds Eve's
information about Bob's outcome~\cite{devetakwinter2005,gen_navascues2006,gen_garciapatron2006}.
For an ideal rank-one measurement on the Gaussian state with
covariance $\gamma$, write $\nu_\pm$ for its symplectic eigenvalues
and $\nu_{c,m}$ for the conditional eigenvalue on Alice's side. Then
\begin{align}
 \chi_G^{(m)}&=\sum_{\pm} g\!\left(\frac{\nu_\pm-1}{2}\right)
   -g\!\left(\frac{\nu_{c,m}-1}{2}\right),\nonumber\\
 g(t)&=(t+1)\log_2(t+1)-t\log_2 t ,
 \label{eq:holevo-main}
\end{align}
with $g(0)=0$. These eigenvalues are determined or bounded by
the covariance data, with no restriction to the fitted weights.
Appendix~\ref{app:cv} derives both terms and specifies the extra
quadrature data needed for this separate calculation. A composable
finite-key analysis requires further steps~\cite{gen_leverrier2015}.

\section{Numerical illustration with BBM92 on a MadQCI optical span}
\label{sec:madqci-l8}

Can a link deliver coincidences at the expected rate while its
correlations depart from calibration? We return to BBM92 to examine
this question in a controlled simulation. The Quevedo--Quijano span
(L8) of MadQCI supplies a length of $33.1~\mathrm{km}$ and a loss of
$11.80~\mathrm{dB}$~\cite{madqci2024,optical2026}. The source and
receivers are a proposed experimental configuration. All the counts
discussed here are synthetic. The other protocols enter the analysis
through their measurement laws and await separate numerical studies.

\subsection{Reference and acquisition}
\label{sec:l8-simulation}
\label{sec:l8-calibration-assumptions}

The source emits independent pairs with Poisson mean $\mu=0.02$ per
gate and visibility $V=0.98$. Each receiver has $25\%$ detector
efficiency and $1~\mathrm{dB}$ of internal loss. The fibre attenuation
applies on Bob's arm. With the timing and noise parameters in
Appendix~\ref{app:attack-simulation}, the threshold model gives
\begin{align}
  \eta_A&=0.19611580, & \eta_{B8}&=0.01295724,\nonumber\\
  u_8&=1.27056\times10^{-5},&
  \Coinc_8&=5.16345\times10^{-5},\nonumber\\
  K_8&=7.73067\times10^4 .
  \label{eq:l8-optical-response}
\end{align}
The reference error probability in either basis is therefore
\begin{equation}
  q^0_{8,\nu}=\tfrac12[1-K_8\sinh(u_8V)]
      \simeq 0.0187083 .
  \label{eq:l8-null-qber}
\end{equation}
In particular, the reference includes accidental coincidences.
Replacing it by $(1-V)/2=0.01$ would introduce a discrepancy even
in an undisturbed experiment.

The generator independently applies a measure-and-prepare channel
to Bob's photon with probability $f=0.10$, choosing $Z$ with
conditional probability $z=0.30$. This changes the correlations
without changing the transmission. The components of the imposed
disturbance are
\begin{equation}
  (\lambda_Z,\lambda_X)=(f(1-z),fz)=(0.070,0.030).
  \label{eq:l8-injected-lambda}
\end{equation}
Most interventions use $X$, so the larger error increment should
occur in $Z$. Neither input enters the reference test.

Alice and Bob choose their bases independently and uniformly.
A block ends after $10\,000$ accepted same-basis coincidences,
counted over both bases together. With a pulse frequency
$F_{\rm p}=100~\mathrm{kHz}$, the mean time per block is
\begin{equation}
  \ex[t_{\rm block}]
  =\frac{10\,000}{F_{\rm p}\Coinc_8/2}
  \simeq 3873.38~\mathrm{s}.
  \label{eq:l8-duration}
\end{equation}
The factor $1/2$ is the probability of matching bases. The simulated
mean over 50 independent blocks is $3873.53~\mathrm{s}$, about
$64.6$ minutes. The mean probability of Bob registering a click given
an Alice click and matching bases agrees with the model to six
decimal places
($0.013189$). Both rate diagnostics are consistent with calibration.

\begin{figure*}[t]
\centering
\begin{tikzpicture}[font=\small,draw=Slate,line cap=round,
  l8axis/.style={thin,draw=Slate},
  l8tick/.style={font=\footnotesize,text=black},
  l8grid/.style={draw=Slate!20,thin},
  l8obs/.style={fill=Coral,draw=white,line width=.35pt},
  l8given/.style={draw=UPMBlue,line width=1.2pt},
  l8range/.style={draw=Coral,line width=1.15pt}]
% Error rates, given in per cent. The vertical offsets distinguish
% the prediction and the sample even when they almost coincide.
\begin{scope}[x=.79cm,y=1cm]
\node[anchor=west,font=\small\bfseries] at (-.58,3.54) {(a) Basis error rates};
\foreach \x in {0,1,2,3,4,5,6}{
  \draw[l8grid] (\x,.38)--(\x,2.95);
  \node[l8tick] at (\x,.13) {\x};
}
\draw[l8axis] (0,.38)--(6,.38);
\node at (3,-.34) {QBER (\%)};
\draw[Slate,dashed,line width=.85pt] (1.87083,.38)--(1.87083,2.95);
\node[font=\footnotesize,text=Slate,anchor=south] at (1.87083,2.89)
  {Reference};
\foreach \y/\basisname/\qobs/\qmodel in {2.28/Z/5.205549/5.23987,1.08/X/3.275110/3.31470}{
  \node[anchor=east] at (0,\y) {$\basisname$};
  \draw[Slate!55,line width=.65pt] (1.87083,\y)--(\qobs,\y);
  \draw[l8given] (\qmodel,\y+.14) circle[radius=2.35pt];
  \path[l8obs] (\qobs,\y-.14) circle[radius=2.75pt];
}
\end{scope}
% Coordinates in the disturbance plane.
\begin{scope}[shift={(6.47,0)},x=1.02cm,y=1cm]
\node[anchor=west,font=\small\bfseries] at (-.82,3.54) {(b) Inferred components};
\foreach \x/\v in {0/0.066,1.33333/0.068,2.66667/0.070,4/0.072}{
  \draw[l8grid] (\x,.38)--(\x,2.98);
  \node[l8tick] at (\x,.13) {\v};
}
\foreach \y/\v in {.38/0.027,.98/0.028,1.58/0.029,2.18/0.030,2.78/0.031}{
  \draw[l8grid] (0,\y)--(4,\y);
  \node[l8tick,anchor=east] at (0,\y) {\v};
}
\draw[l8axis] (0,2.98)--(0,.38)--(4,.38);
\node at (2,-.34) {$\lambda_Z$};
\node[rotate=90] at (-.98,1.68) {$\lambda_X$};
\draw[draw=UPMBlue!75,fill=UPMBlue!8,fill opacity=.8]
  (.819233,.697238) rectangle (3.581673,2.692892);
\draw[l8given,fill=white] (2.666667,2.18) circle[radius=2.55pt];
\path[l8obs] (2.1913,1.68644) circle[radius=2.9pt];
\end{scope}
% Projected parameter intervals from the reported rounded limits.
\begin{scope}[shift={(12.10,0)},x=1cm,y=1cm]
\node[anchor=west,font=\small\bfseries] at (-.57,3.54) {(c) Parameter estimates};
\foreach \y/\parameter/\leftv/\midv/\rightv/\lo/\est/\hi/\truepos in {
  2.67/f/0.094/0.099/0.104/.303031/1.785743/3.290932/2.4,
  1.08/z/0.270/0.295/0.320/.667649/2.105962/3.566121/2.4}{
  \node[anchor=east] at (-.10,\y) {$\parameter$};
  \draw[l8axis] (0,\y-.37)--(4,\y-.37);
  \foreach \x/\v in {0/\leftv,2/\midv,4/\rightv}{
    \draw[l8axis] (\x,\y-.37)--(\x,\y-.44);
    \node[l8tick] at (\x,\y-.67) {\v};
  }
  \draw[l8range] (\lo,\y)--(\hi,\y);
  \foreach \x in {\lo,\hi}
    \draw[l8range] (\x,\y-.086)--(\x,\y+.086);
  \path[l8obs] (\est,\y) circle[radius=2.9pt];
  \draw[l8given,fill=white] (\truepos,\y) circle[radius=2.55pt];
}
\end{scope}
\draw[l8given] (4.38,-.97) circle[radius=2.35pt];
\node[anchor=west,font=\footnotesize] at (4.55,-.97)
 {Injected model};
\path[l8obs] (8.41,-.97) circle[radius=2.75pt];
\node[anchor=west,font=\footnotesize] at (8.58,-.97)
 {Simulated sample};
\end{tikzpicture}
\caption{BBM92 simulation for the L8 optical budget.
(a) The common reference and the two predictions from the injected
model are fixed before sampling. The small vertical offsets separate
predicted and observed rates. (b) The shaded rectangle is the
image of simultaneous Clopper--Pearson intervals under the inverse
detector law, with joint coverage of at least $95\%$ for L8.
(c) Projections of that region onto the two parameter axes.
The scales for $f$ and $z$ differ.}
\label{fig:l8-qber-decision}
\label{fig:l8-lambda-plane}
\label{fig:l8-fz-reconstruction}
\end{figure*}
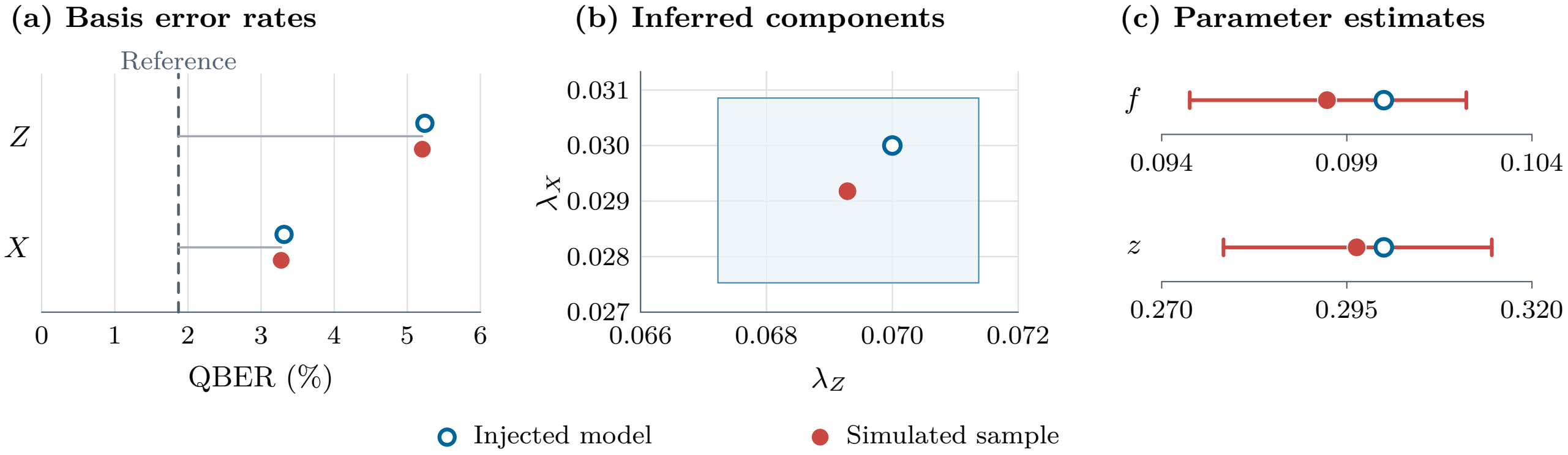

\subsection{Testing the reference}

The $500\,000$ accepted records are distributed among the eight
categories in Table~\ref{tab:l8-pooled}. Pooling the integer counts
weights each block by its actual sample size in the corresponding
basis. In $(Z,X)$ order, the forward prediction and the pooled
estimates give
\begin{align}
 (q^{\rm inj}_{8,Z},q^{\rm inj}_{8,X})
     &\simeq(0.0523987,0.0331470),\label{eq:l8-predicted-qber}\\
 (\widehat q_{8,Z},\widehat q_{8,X})
     &\simeq(0.0520555,0.0327511).\label{eq:l8-observed-qber}
\end{align}
Both rates exceed the common reference
[Fig.~\ref{fig:l8-qber-decision}(a)]. For the full count vector,
the Pearson discrepancy is $T_8=17\,864.46$. The largest discrepancy
in $\MCN=1999$ multinomial null samples was $26.44$, so the rank
$p$-value reaches the smallest value this ensemble can resolve.

\begin{table}[t]
\caption{Pooled BBM92 counts for L8. The error count is the
sum of the $01$ and $10$ columns.}
\label{tab:l8-pooled}
\centering
\small
\begin{tabular}{@{}crrrrrr@{}}
\toprule
Basis & $00$ & $01$ & $10$ & $11$ & $n_\nu$ & $D_\nu$ \\
\midrule
$ZZ$ & 118738 & 6542 & 6489 & 118560 & 250329 & 13031 \\
$XX$ & 120993 & 4083 & 4094 & 120501 & 249671 & 8177 \\
\bottomrule
\end{tabular}
\end{table}

The predeclared family comprises the joint test and two directional
tests on each of nine links, excluding the back-to-back control. At $\alpha=0.05$,
\begin{equation}
 p_8^\chi=\frac{1}{2000}=0.0005
 < \frac{0.05}{27}\simeq 0.00185 .
 \label{eq:l8-holm-first}
\end{equation}
The joint test therefore rejects at the most stringent Holm
threshold, regardless of the ordering of the other tests.
The one-sided exact binomial tests at this same threshold require
at least $4882$ and $4870$ errors in $Z$ and $X$, respectively.
Both conditions are met. The correlation data thus reject
$\mathsf H_{0,8}$ despite the agreement in reception rates.

\subsection{Detection probability for a single acquisition}
\label{sec:power-l8}

Consider a separate planning question. If the intervention
$(f,z)=(0.10,0.30)$ persists throughout a single acquisition of
$N=10\,000$ accepted events, how often would the monitor flag
L8? Use one decision per link with the same 27-test family.
Even the less affected $X$ basis gives a useful lower bound.
Let $k(n)$ be the critical count in Eq.~\eqref{eq:k-definition}
for $n$ accepted $X$ events at level $0.05/27$. Under the assumed
stationary source, $n$ is binomial with parameters $N$ and $1/2$.
The conditional probability of crossing this conservative
threshold is
\begin{equation}
 \pi_X(n)=\Pr\{\mathrm{Bin}(n,q^{\rm inj}_{8,X})\ge k(n)\}.
\end{equation}
Averaging over the random basis total gives
\begin{align}
 P_{{\rm D},8}((f,z);N)
 &\ge\sum_{n=0}^{N}\binom Nn 2^{-N}\pi_X(n)\nonumber\\
 &\simeq 0.999783 .
 \label{eq:l8-power}
\end{align}
The sum uses the forward prediction $q^{\rm inj}_{8,X}$ and
the calibrated $q^0_{8,X}$ at full precision. It omits the
additional opportunities for detection in the $Z$ and joint tests.
This calculation predicts power above $99.9\%$ at a mean exposure
of $64.6$ minutes for this particular model. The acquisition
ends at a count target, so the elapsed time is random. The bound
assumes an exact reference and a single planned assessment.
The pooled campaign above supplies one observed network decision.
Applying the test repeatedly to its 50 blocks would require a
new false-alarm allocation.

\subsection{Reconstructing the imposed disturbance}

The calibrated inverse of Eq.~\eqref{eq:inverse} maps the two observed rates to an interior
point of the component simplex [Fig.~\ref{fig:l8-lambda-plane}(b)].
The maximum-likelihood estimates are
\begin{align}
 (\widehat\lambda_{8,Z},\widehat\lambda_{8,X})
   &\simeq (0.069287,0.029177),\label{eq:l8-lambda-hat}\\
 (\widehat f_8,\widehat z_8)&\simeq(0.098464,0.296325).
 \label{eq:l8-fz-hat}
\end{align}
We assign $0.0125$ to each of the four binomial tails and invert
the exact Clopper--Pearson limits of Appendix~\ref{app:statistics}. The resulting component rectangle
contains the imposed point $(0.070,0.030)$. Its projections are
\begin{align}
  f_8&\in[0.094758,0.102227],\nonumber\\
  z_8&\in[0.278346,0.314577].
  \label{eq:l8-fz-CP}
\end{align}
Endpoints are rounded. The first Cornish--Fisher approximation
changes each projected endpoint by less than $2\times10^{-7}$ in
this sample. The wider interval for $z$ reflects division by the
total disturbance [Fig.~\ref{fig:l8-fz-reconstruction}(c)].
The simultaneous coverage statement applies to the prespecified
span over repeated acquisitions, before conditioning on an alarm.

\subsection{A check beyond the fitted error rates}

Two parameters can reproduce two error rates exactly at an
interior solution. The remaining counts provide a further check.
For every admissible pair of disturbance components,
Eq.~\eqref{eq:accepted} predicts equal probabilities within
each pair of cells $00,11$ and $01,10$ in each basis.
Conditional on the four pair totals $m_b$, the first cell counts
$X_b$ are independent $\mathrm{Bin}(m_b,1/2)$ variables. Thus
\begin{equation}
 T_{\rm sym}=\sum_{b:m_b>0}\frac{(2X_b-m_b)^2}{m_b}=1.3662 .
 \label{eq:symmetry}
\end{equation}
A conditional rank comparison gives $p_{\rm sym}=0.845$.
The data disagree sharply with the reference contrasts while
remaining compatible with this within-pair symmetry. This is a
supplementary model check, separate from the 27 alarm tests.

In this example the mechanism is known from the design of the
simulation. On a field link the same records would establish a
departure from the reference. Assigning that departure to a
physical mechanism would require independent checks of the
calibration and of competing explanations.

\section{Discussion and conclusions}
\label{sec:conclusions}

The simulated link continued to supply coincidences at its
calibrated rate during partial interception. Monitoring reception
alone would have missed the change. The two basis error rates
triggered an integrity alarm even after the network correction.
For a single assessment of $10\,000$ coincidences, our
model predicts a detection probability above $99.9\%$ for the
specified intervention, with a network false-alarm probability
of at most $5\%$. Both bounds assume an exact reference.
Correctness and secrecy of any delivered key must still follow
from the protocol's security proof.

In BBM92, two error counts with their basis totals determine the
two fitted components, while the full tables still allow an
independent question about outcome symmetry. In BB84 the same
two contrasts arise from the action of the channel on observables.
This explains why the source may change while the inverse survives,
and why the optical response must still be calibrated.

The rank of the response tells us which reductions of the data
are reversible. The E91 correlators determine two columns even
when a diagonal entry vanishes. The B92 odds recover information
lost on pooling conclusive errors. At a relay, two measured
parity contractions generally leave their allocation to the arms
undetermined. In the CV examples the choice between covariance
and noise decides which disturbance is visible.

An experimental report should therefore give the reference
decision, the compatible parameter set and the model checks
separately. An alarm calls for investigation of the source,
route, receiver and selection rule before a cause is assigned.
Controlled perturbations with blinded labels can test the response
during commissioning. Later inspections need a declared calibration
lifetime and a policy for repeated testing.

The MadQCI calculation demonstrates this procedure numerically
for BBM92 under a specified optical model. The acquisition time and
precision depend on that model. Future MadQCI studies can use
the same span budgets to compare how much exposure each of the
other instruments needs to resolve a specified change. The choice
of observable comes first. If two disturbances have identical
responses, a longer acquisition cannot separate them. A different
setting or a less compressed record can.

\begin{acknowledgments}
%\raggedright
The author acknowledges support from the Complementary Actions of MadQuantum-CM programme of the Comunidad de Madrid (M260021204), and the Hub Nacional de Comunicaciones Cu\'anticas of the Ministerio para la Transformaci\'on Digital y de la Funci\'on P\'ublica, Spain (TSI-100152-2025-1).
\end{acknowledgments}

\appendix

\clearpage
\section{From a Poisson source to a detected correlation}
\label{app:optics}
\subsection{Two-sided acceptance}

Use independent detection of the two photons conditional on the
emitted pair and threshold outputs that latch for one gate. Let
$d_A,d_B$ denote mean background counts per output per gate. The
effective efficiencies include path attenuation and timing acceptance
as in Eq.~\eqref{eq:l8-effective-efficiencies}. Write
\begin{align}
 a_j&=\mu\eta_A+2d_A,\qquad b_j=\mu\eta_{Bj}+2d_B,\nonumber\\
 u_j&=\mu\eta_A\eta_{Bj}/4 .
 \label{eq:aux}
\end{align}
The notation $a_j$ is convenient even when Alice's local arm is
the same for all links. If a pair causes a specified event with
probability $\xi$, the probability that none of the pairs does so is
\begin{equation}
 \sum_{n\ge0}e^{-\mu}\frac{\mu^n}{n!}(1-\xi)^n=e^{-\mu\xi}.
\end{equation}
Let $A,B$ denote at least one click on the corresponding side.
One pair causes at least one detection on either side with probability
$\eta_A+\eta_{Bj}-\eta_A\eta_{Bj}$. Multiplying the absence
probability by the background survival factors gives
\begin{align}
 \Pr(\bar A)&=e^{-a_j},\qquad \Pr(\bar B)=e^{-b_j},\nonumber\\
 \Pr(\bar A\cap\bar B)&=\exp[-a_j-b_j+4u_j].
 \label{eq:no-both-receivers}
\end{align}
Inclusion--exclusion then yields
\begin{equation}
 \Coinc_j=\Pr(A\cap B)=1-e^{-a_j}-e^{-b_j}+e^{-a_j-b_j+4u_j}.
 \label{eq:coinc}
\end{equation}
This probability counts same-pair, different-pair and background
coincidences before basis sifting. Neither component enters it
because the model changes the allocation of outcomes between
detectors of equal efficiency and leaves the total photon number
unchanged.

\subsection{Signed numerator and double clicks}

For a pair measured in a common basis, the marginals are uniform.
The four pre-detection probabilities are
\begin{equation}
 p_{rs}^{(\nu)}=\tfrac14[1+(-1)^{r+s}\gamma_\nu].
 \label{eq:prs}
\end{equation}
For selected outputs $A_r,B_s$ the one-pair probability of a
signal click in their union is
\begin{equation}
 \xi_{rs}^{(\nu)}
 =\eta_A/2+\eta_{Bj}/2-\eta_A\eta_{Bj}p_{rs}^{(\nu)} .
 \label{eq:selected-union}
\end{equation}
The subtraction removes a double count when both photons of the
same pair reach the selected outputs. Thus
\begin{align}
 P_{rs}^{00}
 &\equiv\Pr(\bar A_r\cap\bar B_s)
 =e^{-\mu\xi_{rs}^{(\nu)}-d_A-d_B}\nonumber\\
 &=e^{-(a_j+b_j)/2+u_j[1+(-1)^{r+s}\gamma_\nu]},\\
 \Pr(A_r\cap B_s)&=1-e^{-a_j/2}-e^{-b_j/2}+P_{rs}^{00}.
 \label{eq:pair-click-prob}
\end{align}
The four events $A_r\cap B_s$ can overlap. Conditional on the detector
mask, the mean signed bit on Alice's side is
$\ind_{A_0}-\ind_{A_1}$, with zero assigned to an empty gate.
A fair double-click assignment also has conditional mean zero.
Because the two tie-breaking bits are independent, their conditional
signed product has mean
$(\ind_{A_0}-\ind_{A_1})(\ind_{B_0}-\ind_{B_1})$. Taking expectation
gives
\begin{align}
 S_{j,\nu}
 &=\sum_{r,s}(-1)^{r+s}\Pr(A_r\cap B_s)\nonumber\\
 &=2e^{-(a_j+b_j)/2+u_j}
           (e^{u_j\gamma_\nu}-e^{-u_j\gamma_\nu})\nonumber\\
 &=4e^{-(a_j+b_j)/2+u_j}\sinh(u_j\gamma_\nu).
 \label{eq:signed-sinh}
\end{align}
Conditioning on a coincidence proves Eq.~\eqref{eq:response} with
\begin{equation}
 \Corr_{j,\nu}=S_{j,\nu}/\Coinc_j,\qquad
 K_j=\frac{4e^{-(a_j+b_j)/2+u_j}}{\Coinc_j}.
 \label{eq:K}
\end{equation}
A different rule for double clicks, correlated background, intensity
fluctuations or asymmetric output efficiencies changes this
calculation. The factorisation through a single scalar $\gamma_\nu$
then needs experimental justification.

\subsection{The eight-category law}

Let $\zeta_A,\zeta_B$ be the two probabilities of selecting $Z$.
For the basis-independent acceptance above the common-basis weights
conditional on acceptance are
\begin{equation}
 w_{j,Z}=\frac{\zeta_A\zeta_B}
 {\zeta_A\zeta_B+(1-\zeta_A)(1-\zeta_B)},\qquad
 w_{j,X}=1-w_{j,Z}.
 \label{eq:weights}
\end{equation}
These are setting frequencies, distinct from the operation weights
of Theorem~\ref{thm:rank}. Simultaneously exchanging both output
labels preserves the law, so that the conditional bit marginals remain
balanced. Multiplication by the setting weights gives
\begin{align}
 p_{j,\nu;rs}&=\frac{w_{j,\nu}}{4}
       [1+(-1)^{r+s}\Corr_{j,\nu}],\label{eq:accepted}\\
 p^0_{j,\nu;rs}&=\frac{w_{j,\nu}}{4}
       [1+(-1)^{r+s}K_j\sinh\kappa_j].
 \label{eq:p0}
\end{align}
The conditional null on link $j$ is
$\mathsf H_{0,j}\colon\mathbf N_j\mid N_j\sim
\operatorname{Multinomial}(N_j,\mathbf p_j^0)$ with
$N_j=n_{j,Z}+n_{j,X}$. If yields differ by setting the matching
probabilities in Eq.~\eqref{eq:weights} must each be multiplied
by the corresponding yield before normalisation.

\section{Optical inversion in two distinct limits}
\label{app:expansion}

\subsection{Weak intervention at fixed apparatus}
\label{sec:weak-inversion}
Suppress $j$ and put $x_\nu=q_\nu-q^0$. From
Eq.~\eqref{eq:g-recall},
\begin{align}
 x_\nu
 &=\tfrac K2[\sinh\kappa-\sinh(\kappa-\kappa\lambda_\nu)]
 \nonumber\\
 &=A\lambda_\nu-B\lambda_\nu^2+O(\lambda_\nu^3),\\
 A&=\tfrac12K\kappa\cosh\kappa,\qquad
 B=\tfrac14K\kappa^2\sinh\kappa.
 \label{eq:AB-coefficients}
\end{align}
Inserting $\lambda_\nu=c_1x_\nu+c_2x_\nu^2+O(x_\nu^3)$
and matching powers gives $Ac_1=1$ and $Ac_2=Bc_1^2$. Therefore
\begin{align}
 \lambda_\nu
 &=\frac{x_\nu}A+\frac B{A^3}x_\nu^2+O(x_\nu^3)\nonumber\\
 &=\frac{2x_\nu}{K\kappa\cosh\kappa}
 +\frac{2\sinh\kappa\, x_\nu^2}{K^2\kappa\cosh^3\kappa}
 +O(x_\nu^3).
 \label{eq:lambda-second-order}
\end{align}
Write $S=x_Z+x_X$, $Q=x_Z^2+x_X^2$ and
$b=B/A^2=\sinh\kappa/(K\cosh^2\kappa)$. On the physical side
$x_Z,x_X\ge0$,
\begin{align}
 f&=\frac{S+bQ}{A}+O(S^3),\\
 z&=\frac{x_X+b x_X^2}{S+bQ}+O(S^2),\qquad S>0 .
 \label{eq:z-second-order}
\end{align}
There is no bivariate Taylor series for $z$ at the origin. On a
ray $x_\nu=\varepsilon a_\nu$, $a_Z+a_X>0$, expansion of the
ratio yields
\begin{align}
 z={}&\frac{a_X}{a_Z+a_X}
 +\varepsilon b\frac{a_Xa_Z(a_X-a_Z)}{(a_Z+a_X)^2}
 +O(\varepsilon^2).
 \label{eq:z-direction-expansion}
\end{align}
The leading value depends on the ray. This is the deterministic
counterpart of the loss of statistical precision near $f=0$.

\subsection{Weak clicks at fixed intervention}
\label{sec:transparent-single-pair}

Now let $\kappa$ be small while $0\le\lambda_\nu\le1$ need not
be small. Division by $\Gamma^0=K\sinh\kappa$ removes the common
optical factor. With $t_\nu=1-\lambda_\nu$,
\begin{align}
 \frac{\Gamma_\nu}{\Gamma^0}
 &=\frac{\sinh(\kappa t_\nu)}{\sinh\kappa}\nonumber\\
 &=t_\nu+\frac{\kappa^2}{6}(t_\nu^3-t_\nu)+O(\kappa^4).
 \label{eq:weak-ratio}
\end{align}
The remainder is uniform in $t_\nu\in[0,1]$. Thus
$2x_\nu/(1-2q^0)=\lambda_\nu+O(\kappa^2)$ even for appreciable
intervention. A statistically useful inversion still requires a
baseline contrast resolved above its uncertainty. In a transparent
single-pair experiment $1-2q^0=V$ exactly. In the threshold model
it is $K\sinh(uV)$ even when $\kappa\ll1$.

\subsection{Why visibility must be constrained}

If $K,u$ are known, set
$y_\nu=u^{-1}\arsinh(\Gamma_\nu/K)=V(1-\lambda_\nu)$.
For nonnegative $y_\nu$ and unknown positive $V$, all values in
\begin{equation}
 \max(y_Z,y_X)\le V\le\min(1,y_Z+y_X)
 \label{eq:visibility}
\end{equation}
give admissible $\lambda_\nu=1-y_\nu/V$ when the interval is
nonempty and $V>0$. The lower bound enforces positivity and the
upper bound enforces $f\le1$. In general there is a continuum of
solutions. A reference run with known $K,u$ fixes $V$ through
$\Gamma^0$ independently of the monitored data. Uncertain calibration
can be carried through Eq.~\eqref{eq:joint-region}.

\section{Likelihood, power and simultaneous uncertainty}
\label{app:statistics}
\subsection{Likelihood and constrained estimation}

Condition on positive basis totals. Under Eq.~\eqref{eq:accepted}
the counts of disagreements in different bases are independent
binomials. Each equal-outcome cell has probability $(1-q_\nu)/2$
within its setting and each unequal cell $q_\nu/2$. Consequently
all dependence of the full likelihood on the two components is
contained in the two disagreement counts. With link index suppressed,
\begin{align}
 \ell&=\sum_\nu\left[D_\nu\log q_\nu+
 (n_\nu-D_\nu)\log(1-q_\nu)\right]+\mathrm{const},\nonumber\\
 q_\nu&=g_\nu(\lambda_\nu),\\
 \partial_{\lambda_\nu}\ell
 &=g_\nu'(\lambda_\nu)
 \frac{D_\nu-n_\nu q_\nu}{q_\nu(1-q_\nu)}.
 \label{eq:likelihood}
\end{align}
At an interior solution with nonvanishing slopes,
$\widehat q_\nu=D_\nu/n_\nu$ maximises each binomial likelihood.
If both inverse images form a point of $\Delta$, this point maximises
the joint likelihood. For the optical law the inverse is
Eq.~\eqref{eq:inverse}. For effective projectors it is
Eq.~\eqref{eq:gen-normalised-excess}. In general a moment inverse is
a maximum-likelihood estimate only when justified by the retained
sampling model~\cite{efz_lehmann}.

For an infeasible inverse in this separable model, compare the maxima
on $\lambda_Z=0$, $\lambda_X=0$ and $\lambda_Z+\lambda_X=1$,
including all vertices. On the last edge one maximises
$\ell_Z(t)+\ell_X(1-t)$ over $0\le t\le1$. Clipping each coordinate
independently need not respect the sum constraint. If a necessary
setting is absent, retain the compatible set. At the origin the
conditional bias has no unique value, so ordinary interior
likelihood asymptotics may fail~\cite{efz_selfliang}.

\subsection{Power at a specified exposure}
\label{sec:power}

For $m$ tests let $v=\alpha/m$. An upper-tail test with $n$ trials
and exact null $q^0$ has conservative critical count
\begin{align}
 k&=\min\{r\in\{0,\ldots,n+1\}:\nonumber\\
 &\hspace{18mm}\Pr[\mathrm{Bin}(n,q^0)\ge r]\le v\}.
 \label{eq:k-definition}
\end{align}
The value $n+1$ means there is no attainable rejection at that
level. At $q=g(\lambda)$ the probability of satisfying this first
Holm threshold is
\begin{equation}
 \pi(n,\lambda)=\sum_{d=k}^{n}\binom nd
             g(\lambda)^d[1-g(\lambda)]^{n-d}.
 \label{eq:power}
\end{equation}
Any such test must be rejected by the step-down procedure. Hence
this probability lower-bounds the rejection probability of that
test, regardless of other tests. Conditional on the two totals,
$1-(1-\pi_Z)(1-\pi_X)$ lower-bounds the link flag probability
under the independent binomial model. For the design with fixed $N$
accepted records, average this expression over
$n_Z\sim\mathrm{Bin}(N,w_{j,Z})$, setting $n_X=N-n_Z$.
A randomised calibration or a different stopping rule changes the
power calculation.

For planning, a continuity-corrected approximation is
\begin{equation}
 k_G=\left\lceil nq^0+\tfrac12+
 \Phi^{-1}(1-v)\sqrt{nq^0(1-q^0)}\right\rceil .
 \label{eq:k-gaussian}
\end{equation}
Here $\Phi$ is the standard normal distribution function. The exact
tail determines the decision. For the rank test,
$1/(R_{\rm MC}+1)\le v$ is necessary to resolve the same threshold.
The ordered adjusted values used in a network report are
\begin{equation}
 \widetilde p_{(k)}=\min\{1,\max_{i\le k}(m-i+1)p_{(i)}^*\}.
 \label{eq:adjusted}
\end{equation}
Flag a link if any of its adjusted values is at most $\alpha$.
This rule controls erroneous flags on links satisfying their
reference laws, even if other links have changed.

\subsection{Exact limits and the geometry of the image}
\label{sec:finite-sample-CF}

For joint noncoverage budget $\gamma_j$, assign
$\tau=\gamma_j/4$ to each of two tails in each of two bases.
With $Q(p;a,b)$ the beta quantile, the Clopper--Pearson bounds
for $D$ out of $n$ are~\cite{efz_neyman,clopper}
\begin{align}
 L&=Q(\tau;D,n-D+1),\qquad D>0,\nonumber\\
 U&=Q(1-\tau;D+1,n-D),\qquad D<n.
 \label{eq:CP-lower}
\end{align}
Set $L=0$ at $D=0$, $U=1$ at $D=n$ and use $[0,1]$ for $n=0$.
Inverting each binomial tail bounds its exclusion probability by
$\tau$. A union bound gives simultaneous coverage of at least
$1-\gamma_j$, including after averaging over random basis totals.
The error budget for a reported region and that for alarms serve
different purposes. Multiple simultaneous regions across links
require an allocation across those links too.

For monotone $g_\nu$ intersect $[L_\nu^{q},U_\nu^{q}]$ with
$g_\nu([0,1])$, apply $g_\nu^{-1}$ and sort the endpoints to obtain
$[\ell_\nu,u_\nu]$. This handles either sign of sensitivity.
If either intersection is empty, the entire set is empty. Otherwise
\begin{align}
 \mathcal C_\lambda
 &=([\ell_Z,u_Z]\times[\ell_X,u_X])\cap\Delta,
 \label{eq:gen-component-region}\\
 \mathcal C_{fz}
 &=\{(f,z)\in[0,1]^2:(f(1-z),fz)\in\mathcal C_\lambda\}.
 \label{eq:gen-fz-region}
\end{align}
The set is empty if $\ell_Z+\ell_X>1$. In the remaining cases the
bounds for strength are
\begin{equation}
 f_{\min}=\ell_Z+\ell_X,\qquad
 f_{\max}=\min(1,u_Z+u_X).
\end{equation}
If $f_{\min}>0$, let $b_Z=\min(u_Z,1-\ell_X)$ and
$b_X=\min(u_X,1-\ell_Z)$. Monotonicity of the ratio in its
two arguments gives exact projections
\begin{equation}
 z_{\min}=\frac{\ell_X}{b_Z+\ell_X},\qquad
 z_{\max}=\frac{b_X}{\ell_Z+b_X}.
 \label{eq:exact-z}
\end{equation}
At $f_{\min}=0$ all $(0,z)$ are compatible. The projections alone
do not represent the joint shape of $\mathcal C_{fz}$.
For uncertain calibration use the union over admissible responses
in Eq.~\eqref{eq:joint-region} with a separate calibration budget.

\subsection{Cornish--Fisher comparison}

For a beta variable with parameters $a,b>0$ put $r=a+b$,
$\mu_B=a/r$ and $\sigma_B^2=ab/[r^2(r+1)]$. Its skewness is
\begin{equation}
 G_1=\frac{2(b-a)\sqrt{r+1}}{(r+2)\sqrt{ab}} .
\end{equation}
The leading skewness correction~\cite{cornishfisher} to the Gaussian
quantile, $t_p=\Phi^{-1}(p)$, gives
\begin{equation}
 Q_{\rm CF}(p;a,b)=\mu_B+\sigma_B
 \left[t_p+\frac{G_1}{6}(t_p^2-1)\right].
 \label{eq:CF-beta}
\end{equation}
Use the two different shape pairs in Eq.~\eqref{eq:CP-lower} and
propagate the resulting endpoints as above. Dropping $G_1$ gives
the leading Gaussian approximation. Neither approximation carries
the exact tail guarantee, particularly near the boundary or in
very small tails.

\subsection{Local errors and the weak-signal boundary}
\label{sec:weak-click-uncertainty}

For fixed calibration at an interior point with a differentiable
inverse, the delta method gives
\begin{align}
 v_\nu&\equiv\operatorname{Var}(\widehat\lambda_\nu)
 \simeq\frac{q_\nu(1-q_\nu)}{n_\nu[g_\nu'(\lambda_\nu)]^2},\\
 J&=\frac{\partial(f,z)}{\partial(\lambda_Z,\lambda_X)}
 =\begin{pmatrix}1&1\\-z/f&(1-z)/f\end{pmatrix}.
 \label{eq:gen-fz-jacobian}
\end{align}
The covariance is approximately $J\Sigma_\lambda J^{\mathsf T}$.
For independent components the two diagonal elements are
$v_Z+v_X$ and $[z^2v_Z+(1-z)^2v_X]/f^2$. Shared calibration
can induce off-diagonal terms in $\Sigma_\lambda$.

For a common contrast $C_0=1-2q^0>0$ in the affine limit,
$q_\nu=q^0+C_0\lambda_\nu/2$. Direct multiplication gives
\begin{equation}
 v_\nu=\frac{1}{n_\nu}\left[
 \frac{4q^0(1-q^0)}{C_0^2}+2\lambda_\nu-\lambda_\nu^2\right]
\end{equation}
for the unconstrained inverse. This displays the full quadratic
expansion of $v_Z+v_X$. For $n_Z\simeq n_X\simeq N/2$ and
$0<q^0<1/2$, the leading small-$f$ local standard errors are
\begin{align}
 \sigma_f&\simeq\frac{4\sqrt{q^0(1-q^0)}}{C_0\sqrt N},\nonumber\\
 \sigma_z&\simeq
 \frac{2\sqrt{2q^0(1-q^0)[z^2+(1-z)^2]}}{C_0 f\sqrt N}.
 \label{eq:sigma-z-balanced}
\end{align}
The factor $1/f$ concerns an interior linearisation in a regime
where $f\sqrt N$ is large. It signals the failure of this
approximation close to zero. A bounded estimator of $z$ cannot
have divergent variance. At a noiseless reference the constant
term in $v_\nu$ vanishes and the scaling changes. The set
construction remains applicable in both situations.

\section{Information retained by projective measurements}
\label{app:projective}
\subsection{Separable reference and outcome tables}

The separable state
\begin{align}
 \rho_{\mathrm{sep}}&=\tfrac12\rho_Z+\tfrac12\rho_X,\\
 \rho_\nu&=\tfrac12\sum_{a=0}^{1}
 |a_\nu a_\nu\rangle\langle a_\nu a_\nu|
 \label{eq:gen-separable-example}
\end{align}
has $\langle ZZ\rangle_0=\langle XX\rangle_0=1/2$ and obeys
the same inverse. This demonstrates parameter identification
without entanglement. Whether a source can produce a secret key
is a separate issue. The rank-one branches are entanglement
breaking~\cite{gen_hsr2003}, whereas the mixture with the identity
can retain entanglement. The weight $f$ does not quantify the
entanglement lost.

For binary measurements, the primitive data are the four counts
for each setting pair, including their setting totals. A general
conditional joint law can be written
\begin{equation}
 p(a,b|i,j)=\frac{1+a m_{ij}^A+b m_{ij}^B+ab C_{ij}}4.
 \label{eq:gen-binary-statistics}
\end{equation}
Here $a,b\in\{-1,+1\}$. The counts determine both marginal means
and the correlator.
The QBER gives only $(1-C_{ii})/2$ after the fixed bit convention
has been chosen. Retaining all counts permits a check of the
calibrated marginals, which are lost on pooling.
For measurements of a common bipartite state without setting-dependent postselection,
$m_{ij}^A$ is independent of $j$ and $m_{ij}^B$ is independent of
$i$. The notation retains both indices because acceptance
conditioning can otherwise alter those marginal relations.

For the balanced, symmetric two-component model, the two same-basis
error counts and their sample sizes are sufficient for the binomial
likelihood. For a less symmetric reference they remain identifying
statistics under Theorem~\ref{thm:gen-two-bases}, but the remaining
outcome frequencies can contain additional information and should
be included in the likelihood. In $d$ dimensions one retains
the $d\times d$ outcome table in each basis, including the error
pattern rather than only its sum.

Cross-setting data such as $ZX$ and $XZ$ are not needed to identify
the canonical model once its reference is known. They are useful
for calibrating non-complementary settings and for detecting
coherent rotations or other deviations from the assumed response.
A $Y$ setting supplies a further model check. These additional measurements improve validation. The
original two same-basis tables do not constitute tomography of
an arbitrary channel.
\subsection{Two non-complementary bases and the role of cross statistics}
\label{sec:gen-nonmub}

Let the qubit observables be
$\sigma_Z=\mathbf n\cdot\boldsymbol\sigma$ and
$\sigma_X=\mathbf m\cdot\boldsymbol\sigma$, with known unit vectors
$\mathbf n,\mathbf m$, and write $c=\mathbf n\cdot\mathbf m$.
Projective dephasing projects a Bloch vector onto the measured
axis, so that
\begin{equation}
 \mathcal D_X^*(\sigma_Z)=c\,\sigma_X,\qquad
 \mathcal D_Z^*(\sigma_X)=c\,\sigma_Z.
 \label{eq:gen-nonmub-adjoint}
\end{equation}
Define the calibrated correlations
$C_{\nu\mu}^0=\langle A_\nu\otimes\sigma_\mu\rangle_0$.
For a preparation register the expectation uses the state conditional
on Alice's first setting index. The same-setting correlations after
intervention obey
\begin{align}
 C_{ZZ}
 &=C_{ZZ}^0-\lambda_Z(C_{ZZ}^0-cC_{ZX}^0),\\
 C_{XX}
 &=C_{XX}^0-\lambda_X(C_{XX}^0-cC_{XZ}^0).
 \label{eq:gen-nonmub-response}
\end{align}
The extension to an anisotropic reference is therefore
\begin{align}
 \lambda_Z&=\frac{C_{ZZ}^0-C_{ZZ}}
                   {C_{ZZ}^0-cC_{ZX}^0},\\
 \lambda_X&=\frac{C_{XX}^0-C_{XX}}
                   {C_{XX}^0-cC_{XZ}^0},
 \label{eq:gen-nonmub-inverse}
\end{align}
provided the denominators are nonzero. Cross-setting reference
correlations appear because the other measurement no longer
removes the monitored observable completely. They cannot generally
be replaced by a single visibility.

For ideal eigenstate preparations with ideal transport ($V=1$),
or an isotropic reference in a common real Bloch plane with
known contrast $V$,
\begin{equation}
 C_{ZZ}^0=C_{XX}^0=V,\qquad
 C_{ZX}^0=C_{XZ}^0=Vc.
\end{equation}
Writing $q_0=(1-V)/2$ gives
\begin{align}
 q_Z-q_0&=\frac{V(1-c^2)}2 f(1-z),\\
 q_X-q_0&=\frac{V(1-c^2)}2 fz,
 \label{eq:gen-nonmub-q}
\end{align}
and hence
\begin{equation}
 \boxed{\begin{aligned}
 \widehat f
 &=\frac{2[(\widehat q_Z-q_0)+(\widehat q_X-q_0)]}
        {V(1-c^2)},\\
 \widehat z
 &=\frac{\widehat q_X-q_0}
 {(\widehat q_Z-q_0)+(\widehat q_X-q_0)}.
 \end{aligned}}
 \label{eq:gen-nonmub-fz}
\end{equation}
Complementarity corresponds to $c=0$ and maximises this response.
When $|c|=1$ the two measurements have the same projectors, up to
relabelling, and the reconstruction fails. Close to that limit,
the inverse exists formally but strongly amplifies statistical
and calibration errors. For the unconstrained affine inverse
with fixed endpoints, for example,
\begin{equation}
 \operatorname{Var}(\widehat\lambda_\nu)
 =\frac{q_\nu(1-q_\nu)}{n_\nu s_\nu^2}.
 \label{eq:gen-sensitivity-variance}
\end{equation}
\subsection{Identifiable parameters and indistinguishable mechanisms}
\label{sec:gen-identifiability-limit}

Even perfect agreement with the two-component model does not
establish that an intercept--resend operation occurred physically.
For canonical qubits,
\begin{equation}
 \mathcal D_\nu(\rho)
 =\frac{\rho+\sigma_\nu\rho\sigma_\nu}{2}.
\end{equation}
Substitution into Eq.~\eqref{eq:gen-channel} gives the exact identity
\begin{equation}
 \boxed{\begin{aligned}
 \mathcal E_{f,z}(\rho)
 ={}&\left(1-\frac f2\right)\rho
   +\frac{fz}{2}\sigma_Z\rho\sigma_Z\\
 &+\frac{f(1-z)}2\sigma_X\rho\sigma_X.
 \end{aligned}}
 \label{eq:gen-random-pauli}
\end{equation}
A random application of Pauli unitaries can therefore produce
the same channel on every input, including entangled inputs.
No measurement on the legitimate systems, even complete process
tomography, distinguishes these implementations of the same
reduced channel. The parameters are identifiable as coordinates
of the stipulated channel family. Interpreting them as an
intervention frequency and a measurement preference is conditional
on that physical model.

Two monitored axes leave further channel ambiguity. For a general
Pauli channel with probabilities $p_I,p_X,p_Y,p_Z$, the observed
contractions determine only
\begin{equation}
 \lambda_Z=2(p_X+p_Y),\qquad
 \lambda_X=2(p_Z+p_Y).
 \label{eq:gen-general-pauli}
\end{equation}
For any component pair in $\Delta$, the family
\begin{align}
 p_Y&=t,\quad
 p_X=\lambda_Z/2-t,\quad p_Z=\lambda_X/2-t,\\
 p_I&=1-(\lambda_Z+\lambda_X)/2+t,\\
 &\hspace{-5mm}0\le t\le\min(\lambda_Z,\lambda_X)/2
 \label{eq:gen-pauli-continuum}
\end{align}
has the same two contractions. The two-branch model selects $t=0$. A continuum is present whenever
both components are strictly positive.

An additional $Y$ measurement tests this restriction. If
$R_\nu=C_{\nu\nu}/C_{\nu\nu}^0$ denotes a calibrated correlation
ratio with nonzero denominator, the declared model predicts
\begin{equation}
 R_Y=1-f=R_Z+R_X-1.
 \label{eq:gen-y-check}
\end{equation}
Within the larger Pauli family,
$R_Y-(R_Z+R_X-1)=4p_Y$. Thus the third axis can falsify a
two-component description that the first two axes would fit
exactly. Agreement with the third axis still cannot distinguish
the identical implementations in Eq.~\eqref{eq:gen-random-pauli}.
Neither the inverse nor rejection of the frozen reference is a
bound on Eve's information or a general key-security proof.

\section{Response calculations for discrete records}
\label{app:discrete-response}

\subsection{Bell correlations in a rotated basis}
\label{app:bell-rotation}

Take the $\Phi^+$ sign convention in the real $Z,X$ plane,
reversing the outcome sign on one side for a singlet.
The two projective observables on Bob's side can be written as
\begin{align}
 B_j&=R_y(\theta_j) Z R_y(\theta_j)^\dagger,
 \qquad \theta_j=(-1)^j\pi/4,\nonumber\\
 R_y(\theta)&=\exp(-i\theta\sigma_Y/2).
 \label{eq:gen-e91-rotation}
\end{align}
These rotations take a Pauli axis outside the fixed Pauli frame.
Only the linear relation between observables is used below.
Let $C_{\mu\nu}=\langle \sigma_\mu\otimes\sigma_\nu\rangle$
for $\mu,\nu\in\{Z,X\}$.
Linearity of the measured observables gives, for every state,
\begin{align}
 E_{00}&=(C_{ZZ}+C_{ZX})/\sqrt2,\nonumber\\
 E_{01}&=(C_{ZZ}-C_{ZX})/\sqrt2,\nonumber\\
 E_{10}&=(C_{XZ}+C_{XX})/\sqrt2,\nonumber\\
 E_{11}&=(C_{XZ}-C_{XX})/\sqrt2.
 \label{eq:gen-e91-forward}
\end{align}
Inverting gives two diagonal and two cross-setting correlations,
\begin{align}
 C_{ZZ}&=(E_{00}+E_{01})/\sqrt2,\nonumber\\
 C_{ZX}&=(E_{00}-E_{01})/\sqrt2,\nonumber\\
 C_{XX}&=(E_{10}-E_{11})/\sqrt2,\nonumber\\
 C_{XZ}&=(E_{10}+E_{11})/\sqrt2.
 \label{eq:gen-e91-tomography-block}
\end{align}
For Bob's channel, dephasing along $\nu$ preserves
$\sigma_\nu$ and dephasing along the other axis removes it.
Consequently
\begin{equation}
 C_{\mu\nu}=(1-\lambda_\nu)C_{\mu\nu}^0,
 \qquad \mu,\nu\in\{Z,X\}.
\end{equation}
This proves the column identity in
Proposition~\ref{prop:bell-columns}. In matrix form the
two columns are rescaled independently. Taking the scalar
product with each reference column yields
Eq.~\eqref{eq:bell-projection}. The two equations left over are
\begin{equation}
 C_{Z\nu}^0 C_{X\nu}-C_{X\nu}^0 C_{Z\nu}=0,
 \qquad \nu\in\{Z,X\}.
 \label{eq:bell-cross-check}
\end{equation}
The residuals are linear in the monitored correlators when
calibration is fixed. They can therefore be tested without dividing
by a possibly small cross correlation.

If both diagonal references are nonzero, a simpler estimator
uses only the diagonal entries,
\begin{align}
 \widehat\lambda_Z
 &=1-\frac{\widehat E_{00}+\widehat E_{01}}
            {\sqrt2 C_{ZZ}^0},\nonumber\\
 \widehat\lambda_X
 &=1-\frac{\widehat E_{10}-\widehat E_{11}}
            {\sqrt2 C_{XX}^0}.
 \label{eq:gen-e91-components}
\end{align}
In terms of the ratios
\begin{equation}
 \widehat R_Z=\widehat C_{ZZ}/C_{ZZ}^0,\qquad
 \widehat R_X=\widehat C_{XX}/C_{XX}^0,
 \label{eq:gen-e91-ratios}
\end{equation}
the estimates for a feasible inverse with $\widehat f>0$ are
\begin{align}
 \widehat f &=2-\widehat R_Z-\widehat R_X,\nonumber\\
 \widehat z &=\frac{1-\widehat R_X}{2-\widehat R_Z-\widehat R_X}.
 \label{eq:gen-e91-fz}
\end{align}
These moment estimates and the full-column projection agree at
the population level under the model. The latter uses information
from nonzero cross correlations. A constrained likelihood can
also use the marginal frequencies in each table if their response
is calibrated.

The CHSH combination is
\begin{align}
 S&=\sqrt2(C_{ZZ}+C_{XX})\nonumber\\
  &=\sqrt2\big[C_{ZZ}^0(1-\lambda_Z)
                 +C_{XX}^0(1-\lambda_X)\big].
 \label{eq:gen-e91-chsh}
\end{align}
For equal diagonal contrasts $V\ne0$, one obtains
$f=2-S/(\sqrt2 V)$. For unequal contrasts this single statistic
generally fails to determine even the sum of the components.

Experimentally, one retains the sixteen binary outcome counts
$N_{ij;ab}$ for $i,j\in\{0,1\}$, together with setting totals
and the acceptance records required by the detector model.
The correlator estimates are
\begin{align}
 \widehat E_{ij}
 &=\frac{N_{ij;++}+N_{ij;--}-N_{ij;+-}-N_{ij;-+}}
        {n_{ij}},\nonumber\\
 n_{ij}&=\sum_{a,b}N_{ij;ab}.
 \label{eq:gen-e91-counts}
\end{align}
For independent setting samples with fixed totals,
\begin{equation}
 \operatorname{Var}(\widehat E_{ij})
 =\frac{1-E_{ij}^2}{n_{ij}},
\end{equation}
so, for example,
\begin{equation}
 \operatorname{Var}(\widehat C_{ZZ})
 =\frac12\left[
 \frac{1-E_{00}^2}{n_{00}}+
 \frac{1-E_{01}^2}{n_{01}}\right].
 \label{eq:gen-e91-variance}
\end{equation}
For joint propagation, let $H$ be the linear map from the ordered vector
$(E_{00},E_{01},E_{10},E_{11})$ to the entries of
Eq.~\eqref{eq:gen-e91-tomography-block}, in the order displayed.
With $D=\operatorname{diag}[(1-E_{ij}^2)/n_{ij}]$ in the same
input order, their covariance matrix is $H D H^{\mathsf T}$.
For example,
\begin{equation}
 \operatorname{Cov}(\widehat C_{ZZ},\widehat C_{ZX})
 =\tfrac12\left(\frac{1-E_{00}^2}{n_{00}}
                 -\frac{1-E_{01}^2}{n_{01}}\right).
\end{equation}
The projected components and the residuals in
Eq.~\eqref{eq:bell-cross-check} are linear functions of these
entries up to constants. Their joint covariance follows by the
same transformation. For exact simultaneous bounds under the
independent binary sampling model, one may instead form simultaneous
binomial intervals for the four probabilities $(1+E_{ij})/2$
and propagate their joint region. If an optical response must be
inverted, start from the observed outcome law, including rejection.
Uncertain reference contrasts require joint propagation.

\subsection{Directed errors in a three-outcome receiver}
\label{app:b92-directed}

\subsubsection{Signal-conditioned probabilities}

Take
\begin{equation}
 |\psi_0\rangle=|0\rangle,
 \qquad
 |\psi_1\rangle=|+\rangle,
 \qquad
 |\langle\psi_0|\psi_1\rangle|^2=\frac12.
 \label{eq:gen-b92-signals}
\end{equation}
Alice's signal label is $a\in\{0,1\}$.  Bob selects a $Z$ or $X$
projective measurement with equal probability.  Outcome $|1\rangle$
excludes $|0\rangle$ and gives bit $1$, while outcome $|-\rangle$ excludes $|+\rangle$ and is assigned the
conclusive bit $0$.  Averaging over Bob's settings gives the three effects
\begin{align}
 M_0&=\frac12|-\rangle\langle-|=\frac{I-X}{4},
 \nonumber\\
 M_1&=\frac12|1\rangle\langle1|=\frac{I-Z}{4},
 \nonumber\\
 M_{?}&=I-M_0-M_1.
 \label{eq:gen-b92-povm}
\end{align}
In the
ideal qubit limit, the two-axis channel gives
\begin{align}
 \rho_0&=\frac{I+(1-\lambda_Z)Z}{2},
 \nonumber\\
 \rho_1&=\frac{I+(1-\lambda_X)X}{2}.
 \label{eq:gen-b92-output-states}
\end{align}
Taking the trace with the three effects gives the complete
conditional probability table
\begin{equation}
 \begin{array}{c|ccc}
  &b=0&b=1&b=?\\ \hline
 a=0&1/4&\lambda_Z/4&(3-\lambda_Z)/4\\
 a=1&\lambda_X/4&1/4&(3-\lambda_X)/4
 \end{array}.
 \label{eq:gen-b92-table}
\end{equation}
The row labels are Alice's prepared signals, and the column labels
are Bob's conclusive bits or his inconclusive result.  The correct
conclusive probability stays at $1/4$, whereas a wrong-basis
intervention creates additional \emph{erroneous conclusive events}.
This is the source of the nonlinear conditional QBER.

A common detection probability $\eta$ multiplies the first
three probabilities by $\eta$ and supplies a separate no-detection
outcome of probability $1-\eta$.  The conditional table among
detected qubits is unchanged.  This simplification requires that
loss and acceptance do not depend on the channel branch, the output
state, or the outcome.  It does not apply to an arbitrary
state-selective filter.

\subsubsection{Conditional and complete likelihoods}

For a parameter-estimation sample, let $C_a$ and $W_a$ count,
respectively, correct and wrong conclusive bits for Alice's
signal $a$.  Define
\begin{equation}
 \widehat\varepsilon_a
 =\frac{W_a}{C_a+W_a},
 \qquad a\in\{0,1\}.
 \label{eq:gen-b92-directed-errors}
\end{equation}
Here $0,1$ index the two prepared signals.  Equation~
\eqref{eq:gen-b92-table} implies
\begin{equation}
 \varepsilon_0=\frac{\lambda_Z}{1+\lambda_Z},
 \qquad
 \varepsilon_1=\frac{\lambda_X}{1+\lambda_X}.
 \label{eq:gen-b92-forward-errors}
\end{equation}
Hence the population inverse is
\begin{equation}
 \lambda_Z=\frac{\varepsilon_0}{1-\varepsilon_0},
 \qquad
 \lambda_X=\frac{\varepsilon_1}{1-\varepsilon_1}.
 \label{eq:gen-b92-lambda-inverse}
\end{equation}
For $C_a>0$, set $\widehat O_a=W_a/C_a$. An admissible
plug-in inverse gives
\begin{equation}
 \widetilde f=\widehat O_0+\widehat O_1,\qquad
 \widetilde z=\frac{\widehat O_1}{\widehat O_0+\widehat O_1}.
 \label{eq:gen-b92-fz-ideal}
\end{equation}
The sample ratio requires $\widetilde f>0$.  These expressions do not
require knowledge of a common scalar loss, since each
$W_a/C_a$ ratio cancels it.  They also tolerate unequal source
probabilities for $a=0,1$ because each error is conditioned on the
prepared label.  The present formula assumes equiprobable receiver settings.

Given the conclusive totals $m_a=C_a+W_a$, the conditional
likelihood for fixed preparation counts and independent trials is
proportional to
\begin{equation}
 \prod_{a=0}^1
 \varepsilon_a^{W_a}(1-\varepsilon_a)^{C_a}.
\end{equation}
An interior feasible inverse maximises this likelihood. For
the complete likelihood, let $I_a$ and $U_a$ count inconclusive
and undetected trials. Write $p_{b|a}$ for the probabilities in
Eq.~\eqref{eq:gen-b92-table} and $\bar a=1-a$. The contribution
of signal $a$, up to a parameter-independent factor, is
\begin{align}
 &(\eta p_{a|a})^{C_a}(\eta p_{\bar a|a})^{W_a}
 (\eta p_{?|a})^{I_a}(1-\eta)^{U_a}.
\end{align}
The conclusive totals now carry information and the optimum
can differ from the conditional estimate. Use a joint fit over
$\Delta$ if the inverse is undefined or falls outside the
admissible domain.

For equal source probabilities and common scalar loss, pooling the
two error directions instead yields
\begin{equation}
 Q_{\rm conc}=
 \frac{\lambda_Z+\lambda_X}{2+\lambda_Z+\lambda_X}
 =\frac{f}{2+f}.
 \label{eq:gen-b92-pooled-error}
\end{equation}
Thus $f=2Q_{\rm conc}/(1-Q_{\rm conc})$, but every $z$ has the
same pooled error at fixed $f$.  The conclusive probability per
received qubit, $(2+f)/8$, also depends only on $f$.  Pooled QBER
and pooled conclusive gain therefore cannot separate the basis
bias in this implementation.  The missing information is the
\emph{direction of the conclusive error relative to the prepared
signal}. Retaining the labels requires no extra quantum setting.

\subsubsection{Nonunit reference contrasts}

Suppose independent calibration gives
aligned, Pauli-diagonal reference output states
\begin{equation}
 \rho_0^0=\frac{I+v_Z Z}{2},
 \qquad
 \rho_1^0=\frac{I+v_X X}{2}.
 \label{eq:gen-b92-reference-states}
\end{equation}
Here $0<v_Z,v_X\leq1$. The relevant reference contrasts are single-qubit
preparation/transport quantities.  Under the declared intervention,
replace $v_\nu$ by $v_\nu(1-\lambda_\nu)$.  The correct conclusive
probability remains $1/4$, while the wrong probability for
$a=0$ becomes $[1-v_Z(1-\lambda_Z)]/4$. The expression for
$a=1$ uses $(v_X,\lambda_X)$.

Writing $\nu(0)=Z$ and $\nu(1)=X$ gives
\begin{align}
 \varepsilon_a
 &=\frac{1-v_{\nu(a)}(1-\lambda_{\nu(a)})}
         {2-v_{\nu(a)}(1-\lambda_{\nu(a)})},
 \nonumber\\
 \varepsilon_a^0
 &=\frac{1-v_{\nu(a)}}{2-v_{\nu(a)}}.
 \label{eq:gen-b92-noisy-forward}
\end{align}
Solving the first equation for the surviving contrast gives
\begin{equation}
 v_{\nu(a)}(1-\lambda_{\nu(a)})
 =\frac{1-2\varepsilon_a}{1-\varepsilon_a}.
\end{equation}
Equivalently, $O_a=1-v_{\nu(a)}(1-\lambda_{\nu(a)})$
and $O_a^0=1-v_{\nu(a)}$. Eliminating the contrast proves
Proposition~\ref{prop:b92-odds}. In measured probabilities,
\begin{equation}
 \boxed{\displaystyle
 d_a\equiv\widetilde\lambda_{\nu(a)}
 =\frac{\widehat\varepsilon_a-\varepsilon_a^0}
 {(1-\widehat\varepsilon_a)(1-2\varepsilon_a^0)}
 }.
 \label{eq:gen-b92-noisy-inverse}
\end{equation}
The desired parameters are consequently
\begin{equation}
 \boxed{
 \widetilde f=d_0+d_1,
 \qquad
 \widetilde z=\frac{d_1}{d_0+d_1}
 }.
 \label{eq:gen-b92-noisy-fz}
\end{equation}
The factor $1-\widehat\varepsilon_a$ is the correction due to
B92's conclusive selection.  Omitting it would systematically
underestimate the intervention outside the infinitesimal-error
limit.

If the inconclusive projective outcomes and Bob's settings are
also retained, an even more direct diagnostic is possible.
Let $u_Z$ be the probability of Bob's $Z$ outcome $|1\rangle$
conditional on Alice's signal $0$, Bob choosing $Z$, and a detected
qubit. Let $u_X$ be the probability of Bob's $X$ outcome $|-\rangle$
conditional on Alice's signal $1$, Bob choosing $X$, and a detected
qubit.  Their
denominators contain \emph{all} outcomes in the corresponding
setting, including the inconclusive one.  Then
\begin{equation}
 u_\nu=\frac{1-v_\nu(1-\lambda_\nu)}{2},
 \qquad
 \lambda_\nu=
 \frac{2(u_\nu-u_\nu^0)}{1-2u_\nu^0}.
 \label{eq:gen-b92-projective-inverse}
\end{equation}
Here the familiar linear contrast inverse reappears because the
conclusive postselection has been removed from the denominator.
Keeping inconclusive results is also valuable for checking the
assumed output-state model, as recognised in more general B92
parameter-estimation analyses~\cite{gen_tamaki2003}.

The extension to a known biased choice of Bob's setting is also
transparent in odds. Let $p_Z,p_X>0$ be the two setting
probabilities, $p_Z+p_X=1$. The wrong outcome for input $0$
requires $Z$ and the correct one requires $X$, with the roles
exchanged for input $1$. Thus, with $k_0=p_Z/p_X$ and
$k_1=p_X/p_Z$,
\begin{equation}
 O_a=k_a[1-v_{\nu(a)}(1-\lambda_{\nu(a)})],\quad
 \lambda_{\nu(a)}=\frac{O_a-O_a^0}{k_a-O_a^0}.
 \label{eq:b92-biased-settings}
\end{equation}
The setting probabilities and scalar detection model must
be common to calibration and monitoring for this expression.

\subsubsection{Signal geometry and loss}

For arbitrary nonorthogonal qubit signals
$|\psi_0\rangle,|\psi_1\rangle$, the random-projector receiver has
\begin{equation}
 M_0=\frac12|\psi_1^\perp\rangle\langle\psi_1^\perp|,
 \qquad
 M_1=\frac12|\psi_0^\perp\rangle\langle\psi_0^\perp|,
 \label{eq:gen-b92-general-effects}
\end{equation}
with $M_?=I-M_0-M_1$ for equiprobable settings. The
signal overlap alone does not determine the response. Both
dephasing axes must be specified. Let $\rho_a^0$ denote the
calibrated state at the point where the additional channel acts.
Propagate the downstream measurement back to that point,
including a no-detection effect when appropriate. For fixed
$Z,X$ dephasing axes the unconditioned probabilities obey
\begin{align}
 p_{b|a}-p_{b|a}^0
 &=R_{ab,Z}\lambda_Z+R_{ab,X}\lambda_X,
 \nonumber\\
 R_{ab,Z}
 &=\operatorname{Tr}\!\left[
 M_b(\mathcal D_X-\mathcal I)(\rho_a^0)\right],
 \nonumber\\
 R_{ab,X}
 &=\operatorname{Tr}\!\left[
 M_b(\mathcal D_Z-\mathcal I)(\rho_a^0)\right].
 \label{eq:gen-b92-general-response}
\end{align}
Here $\mathcal D_\nu$ is the nonselective projective
measure-and-resend channel and $\mathcal I$ the identity channel.
Theorem~\ref{thm:rank} requires two independent columns for full recovery.  If two retained outcome rows $k,l$ have determinant
\begin{equation}
 \mathcal D_{kl}=R_{k,Z}R_{l,X}-R_{k,X}R_{l,Z}\ne0,
\end{equation}
and $\delta p_k=p_k-p_k^0$, the explicit inverse is
\begin{align}
 \lambda_Z&=
 \frac{\delta p_k R_{l,X}-\delta p_l R_{k,X}}
      {\mathcal D_{kl}},
 \nonumber\\
 \lambda_X&=
 \frac{R_{k,Z}\delta p_l-R_{l,Z}\delta p_k}
      {\mathcal D_{kl}}.
 \label{eq:gen-b92-general-inverse}
\end{align}
Additional outcome rows supply model checks. A scalar
efficiency multiplies both response columns equally. If a
selection process depends on the state, the complete effects
must be calibrated before the rank test. More generally, if
the observed law contains unknown efficiencies $\eta_{b|a}$
multiplying the ideal probabilities $p_{b|a}$, a change in a
positive $p_{b|a}$ can be offset locally by a change in an
interior $\eta_{b|a}$ in this unrestricted nuisance model.
The total no-detection probability is then fixed by normalisation
and supplies no extra equation. This is why a two-state
experiment requires independent loss constraints and its own
security analysis \cite{gen_chefles1998,gen_tamaki2003}.

\subsection{Single-photon parity at a relay}
\label{app:mdi-parity}

\subsubsection{From decoy counts to a parity region}

Let $\mu_A,\mu_B$ denote the selected source intensities and
$\nu\in\{Z,X\}$ a common preparation basis.  For every intensity pair
and basis, record the number of emitted pulse pairs, the prepared bit
labels, the successful relay outcomes, their Bell labels, and the
unsuccessful announcements.  An error is determined \emph{after} the
public Bell-dependent parity correction.  If $N,S,W$ denote,
respectively, the emitted, successful, and erroneous trial counts in
one such stratum, then
\begin{equation}
 \widehat Q_{\mu_A\mu_B}^{\nu}=\frac{S}{N},
 \qquad
 \widehat T_{\mu_A\mu_B}^{\nu}=\frac{W}{N},
 \qquad
 \widehat E_{\mu_A\mu_B}^{\nu}=\frac{W}{S}.
 \label{eq:gen-mdi-observed}
\end{equation}
The first two are probabilities per emitted trial. The last is an
error probability conditional on success.  Keeping these
normalisations distinct is essential.

For independent phase-randomised coherent sources, put
$P_\mu(n)=e^{-\mu}\mu^n/n!$.  Under the standard decoy assumption that
the emitted $n$-photon state does not disclose the selected intensity,
the population equations are
\begin{align}
 Q_{\mu_A\mu_B}^{\nu}
 &=\sum_{n,m\geq0}P_{\mu_A}(n)P_{\mu_B}(m)Y_{nm}^{\nu},
 \nonumber\\
 T_{\mu_A\mu_B}^{\nu}
 &=\sum_{n,m\geq0}P_{\mu_A}(n)P_{\mu_B}(m)T_{nm}^{\nu},
 \nonumber\\
 T_{nm}^{\nu}&=Y_{nm}^{\nu}e_{nm}^{\nu}.
 \label{eq:gen-mdi-decoy}
\end{align}
Here $Y_{nm}^{\nu}$ is the success probability conditional on photon
numbers $(n,m)$, and $e_{nm}^{\nu}$ is the corresponding corrected
parity error.  These equations can also be retained separately for
each prepared-bit pair and each announced Bell outcome.
When $S=0$ the two unconditional empirical frequencies
remain defined for $N>0$, while the conditional error estimate
does not. Similarly $C_\nu=1-2e_{11}^{\nu}$ requires a positive
single-photon yield.

For a simultaneous region $\mathcal D_{\rm dec}$ on the decoy
yields, restrict to $0\leq T_{nm}^\nu\leq Y_{nm}^\nu\leq1$.
For positive $Y_{11}^{Z},Y_{11}^{X}$ take its image under
\begin{equation}
 (Y,T)\longmapsto
 \left(\frac{1-2T_{11}^\nu/Y_{11}^\nu}{C_\nu^0}
 \right)_{\nu=Z,X}.
\end{equation}
This projection preserves simultaneous coverage for fixed
nonzero reference contrasts. If calibration uses finite decoy
data, include both sets of yields in the region. A single bound
on $e_{11}^X$ cannot be interpreted as a point estimate of
the basis preference. Photon-number truncation in a numerical
decoy analysis requires bounds on the omitted Poisson mass.

\subsubsection{Bell projections and a fixed general measurement}

For arm $i\in\{A,B\}$ define
\begin{equation}
 \lambda_{i,Z}=f_i(1-z_i),
 \qquad
 \lambda_{i,X}=f_i z_i,
 \label{eq:gen-mdi-lambdas}
\end{equation}
where $z_i$ is the conditional probability of choosing $Z$ on
arm $i$.  The channel is the mixture of no
intervention and the two specified projective measure-and-resend
operations.  On a Pauli component its action is
\begin{equation}
 \sigma_\nu\longmapsto
 (1-\lambda_{i,\nu})\sigma_\nu,
 \qquad \nu\in\{Z,X\}.
 \label{eq:gen-mdi-pauli-action}
\end{equation}

Consider balanced input bits $a,b\in\{+1,-1\}$ and independently
calibrated, aligned Pauli-diagonal source/channel noise.  Write
\begin{align}
 \rho_{i,a}^{\nu}
 &=\frac{I+a\,t_{i,\nu}\sigma_\nu}{2},
 \nonumber\\
 t_{i,\nu}
 &=t_{i,\nu}^{0}(1-\lambda_{i,\nu}).
 \label{eq:gen-mdi-input-states}
\end{align}
The calibrated factors $t_{i,\nu}^{0}$ describe the reference
polarisation or qubit contrast. They need not equal one or be the
same in the two bases.

Let $|B_\ell\rangle$ be an accepted Bell state and define its known
parity sign by
\begin{equation}
 \chi_{\ell,\nu}
 =\langle B_\ell|
   \sigma_\nu\otimes\sigma_\nu
 |B_\ell\rangle\in\{+1,-1\}.
\end{equation}
The signs are fixed by the simultaneous eigenvalues of the commuting
stabilisers $Z\otimes Z$ and $X\otimes X$,
\begin{equation}
 \begin{array}{c|rr}
 \ell&\chi_{\ell,Z}&\chi_{\ell,X}\\\hline
 \Phi^+&+1&+1\\
 \Phi^-&+1&-1\\
 \Psi^+&-1&+1\\
 \Psi^-&-1&-1
 \end{array}.
 \label{eq:gen-mdi-bell-signs}
\end{equation}
A linear-optical analyser may retain a subset of the four
labels. Take the same subset in calibration and monitoring.
For an ideal Bell projection with a state-independent efficiency
$\eta_\ell$, direct evaluation of the Born rule gives
\begin{align}
 p(\ell\mid a,b,\nu)
 &=\eta_\ell\operatorname{Tr}
 \left[
 |B_\ell\rangle\langle B_\ell|
 (\rho_{A,a}^{\nu}\otimes\rho_{B,b}^{\nu})
 \right]
 \nonumber\\
 &=\frac{\eta_\ell}{4}
 \left[1+\chi_{\ell,\nu}ab\,
 t_{A,\nu}t_{B,\nu}\right].
 \label{eq:gen-mdi-born}
\end{align}
The corrected parity score is $\chi_{\ell,\nu}ab$, giving $+1$ for
a correct event and $-1$ for an error.  Averaging over the four
equiprobable input pairs yields
\begin{align}
 \frac14\sum_{a,b}p(\ell\mid a,b,\nu)
 &=\frac{\eta_\ell}{4},
 \nonumber\\
 \frac14\sum_{a,b}\chi_{\ell,\nu}ab\,
 p(\ell\mid a,b,\nu)
 &=\frac{\eta_\ell}{4}t_{A,\nu}t_{B,\nu}.
 \label{eq:gen-mdi-parity-average}
\end{align}
Summing the signed and unsigned averages separately over the
accepted Bell labels and taking their ratio gives $C_\nu=t_{A,\nu}t_{B,\nu}$.

To extend the calculation, let $M_\ell$ be any fixed
positive relay effects on the pair of effective qubits, indexed
by accepted labels, with $\sum_\ell M_\ell\le I_4$ and fixed
scores $\chi_{\ell,\nu}ab$. For independent balanced inputs
the unweighted and signed averages are
\begin{align}
 \frac14\sum_{a,b}\rho_{A,a}^\nu\otimes\rho_{B,b}^\nu
 &=\frac{I_4}{4},\nonumber\\
 \frac14\sum_{a,b}ab\,\rho_{A,a}^\nu\otimes\rho_{B,b}^\nu
 &=\frac{t_{A,\nu}t_{B,\nu}}{4}
   \sigma_\nu\otimes\sigma_\nu .
\end{align}
Taking traces against the effects gives
\begin{align}
 Y_{11}^{\nu}&=\tfrac14\sum_\ell\operatorname{Tr} M_\ell,
 \nonumber\\
 C_\nu&=t_{A,\nu}t_{B,\nu}\,h_\nu,\nonumber\\
 h_\nu&=
 \frac{\sum_\ell\chi_{\ell,\nu}
  \operatorname{Tr}[M_\ell(\sigma_\nu\otimes\sigma_\nu)]}
      {\sum_\ell\operatorname{Tr}M_\ell}.
 \label{eq:mdi-fixed-effect}
\end{align}
For an ideal accepted Bell subset $h_\nu=1$. More generally
$h_\nu$ cancels upon division by $C_\nu^0$ whenever that
reference is nonzero and the same effects apply to all branches.
Substituting Eq.~\eqref{eq:gen-mdi-input-states} proves
Proposition~\ref{prop:mdi-products}. The proof requires the
aligned single-photon input model. Its conclusion does not
extend automatically to mixed photon-number data or to a
measurement varying with hidden branch information.

\subsubsection{Restrictions on the two arms}

If only arm $A$ is subject to an additional intervention, or arm $B$
is held fixed as part of the reference, set
$\lambda_{B,\nu}=0$.  Then
\begin{align}
 \widetilde\lambda_{A,\nu}
 &=1-\frac{1-2\widehat e_{11}^{\nu}}
             {1-2e_{11}^{\nu,0}}
 \nonumber\\
 &=\frac{2(\widehat e_{11}^{\nu}-e_{11}^{\nu,0})}
          {1-2e_{11}^{\nu,0}}.
 \label{eq:gen-mdi-one-arm-lambda}
\end{align}
Writing these two normalised disturbances as $d_Z,d_X$, the
reconstruction is
\begin{equation}
 \boxed{
 \widetilde f_A=d_Z+d_X,
 \qquad
 \widetilde z_A=\frac{d_X}{d_Z+d_X}
 }.
 \label{eq:gen-mdi-one-arm-fz}
\end{equation}
Here $\widehat e_{11}^\nu$ denotes a point estimate from an
explicit decoy inference, when available. The ratio requires a
positive inferred strength. Without a point estimator one applies
the same inverse to the joint region.

With two unknown interventions, the two measured ratios $R_Z,R_X$
determine two products, while $(f_A,z_A,f_B,z_B)$ contain four
unknowns.  In particular,
\begin{equation}
 1-R_\nu
 =\lambda_{A,\nu}+\lambda_{B,\nu}
  -\lambda_{A,\nu}\lambda_{B,\nu}.
 \label{eq:gen-mdi-effective-disturbance}
\end{equation}
Arm interchange leaves the parity products unchanged, and more generally a
continuum of arm decompositions can produce the same products.
The sum $\sum_\nu(1-R_\nu)$ can exceed one and therefore
cannot generally be interpreted as an intervention probability.

Two useful additional assumptions restore an explicit inverse.
If the disturbance on arm $B$ is independently known, then
\begin{equation}
 \lambda_{A,\nu}
 =1-\frac{R_\nu}{1-\lambda_{B,\nu}},
 \qquad 1-\lambda_{B,\nu}>0.
 \label{eq:gen-mdi-known-arm}
\end{equation}
Alternatively, if independent arm interventions are constrained to
have the same parameters, so that
$\lambda_{A,\nu}=\lambda_{B,\nu}=\lambda_\nu$, then
\begin{align}
 \lambda_\nu &=1-\sqrt{R_\nu},\nonumber\\
 f_{\rm arm}&=2-\sqrt{R_Z}-\sqrt{R_X},\nonumber\\
 z_{\rm arm}&=\frac{1-\sqrt{R_X}}{2-\sqrt{R_Z}-\sqrt{R_X}} .
 \label{eq:gen-mdi-symmetric-arms}
\end{align}
The nonnegative root follows from $1-\lambda_\nu\ge0$. Check
$\boldsymbol\lambda\in\Delta$ and use the ratio only for
$f_{\rm arm}>0$. Under independence the probability of at least
one intervention per pair is $1-(1-f_{\rm arm})^2$. Correlated
branch choices generally require a joint distribution.

\subsubsection{Acceptance and the scope of the relay model}

When a branch of weight $w_k$ has mean success probability
$s_k^\nu$, its weight among successful announcements is
\begin{equation}
 w_{k\mid{\rm acc},\nu}
 =\frac{w_k s_k^\nu}{\sum_j w_j s_j^\nu}.
 \label{eq:gen-mdi-selection-weights}
\end{equation}
The balanced, fixed-effect model makes $s_k^\nu$ constant
over $k$. When this condition fails, an inference about incident
signals must account for outcome-resolved gains as well as error
yields. Absent a validated relay model, comparison of the recorded
frequencies with a reference remains possible. An arm-specific
physical interpretation requires additional evidence.

\section{Quadrature likelihoods, calibration and the privacy term}
\label{app:cv}

\subsection{Effective transmission and excess noise}

For a receiver aligned with the modulation axes, linear regression
of the homodyne outcome on its corresponding input gives
\begin{align}
 t_j&=\frac{C_j}{V_{\!M}},
 &T_j&=t_j^2,\label{eq:gen-cv-transmission}\\
 \sigma_j^2&=W_j-\frac{C_j^2}{V_{\!M}},
 &\xi_j&=\frac{\sigma_j^2-1}{T_j},\quad T_j>0.
 \label{eq:gen-cv-excess}
\end{align}
For a phase-insensitive Gaussian channel, $T_x=T_p=T$ and
$\xi_x=\xi_p=\xi$, giving
\begin{equation}
 C_j=\sqrt T\,V_{\!M},\qquad
 W_j=T V_{\!M}+1+T\xi.
 \label{eq:gen-cv-gaussian-channel}
\end{equation}
Here $\xi$ is the excess noise referred to the channel input.

With non-Gaussian data these quantities still describe the best
linear predictor. The residual may depend on the input. If Bob
uses ideal heterodyne detection, the added unit of measurement
noise in each rescaled outcome changes the subtraction in
Eq.~\eqref{eq:gen-cv-excess} from one to two~\cite{gen_weedbrook2012}.
Receiver loss and electronics require a separate calibration.

\subsection{Homodyne measurement and preparation}

Take the reference $\mathcal G_0$ to be a Gaussian attenuator,
$0<T_0\leq1$ and $\xi_0\geq0$. The noise contributed by the channel
and the reference conditional variance are, respectively,
\begin{equation}
 n_0=1-T_0+T_0\xi_0,
 \qquad \sigma_0^2=1+T_0\xi_0.
 \label{eq:gen-cv-reference-noise}
\end{equation}
The physical domain of the branch probabilities is
\begin{equation}
 \begin{aligned}
 w_x&=fz,\qquad w_p=f(1-z),\\
 w_x,w_p&\geq0,\qquad w_x+w_p\leq1.
 \end{aligned}
 \label{eq:gen-cv-weights}
\end{equation}

In the $x$ branch, Eve obtains $m_x=U_x+N_x$, where $N_x$ is a centred
Gaussian variable of variance one, and prepares a normalised squeezed
state with mean $(m_x,0)$ and covariance
\begin{equation}
 S_x=\begin{pmatrix}s&0\\0&s^{-1}\end{pmatrix},
 \qquad 0<s<\infty.
 \label{eq:gen-cv-resend-squeezing}
\end{equation}
The $p$ branch has mean $(0,m_p)$ and covariance
$S_p=\operatorname{diag}(s^{-1},s)$. The ensemble mean energy is
finite for finite modulation and $0<s<\infty$. The choice $s=1$
gives coherent states. For a resend state $\tau_x(m)$, the channel is
\begin{equation}
 \mathcal M_x(\rho)=
 \int_{\mathbb R}\!dm\,
 {}_x\langle m|\rho|m\rangle_x\,\tau_x(m),
 \label{eq:gen-cv-instrument}
\end{equation}
and similarly for $\mathcal M_p$.  The continuum bra--ket notation in
Eq.~\eqref{eq:gen-cv-instrument} denotes the homodyne probability
density.  The overall channel is the completely positive,
trace-preserving mixture
\begin{equation}
 \mathcal E_{f,z}^{\rm CV}
 =\mathcal G_0\circ
 \bigl[(1-f)\mathcal I+w_x\mathcal M_x+w_p\mathcal M_p\bigr].
 \label{eq:gen-cv-mixture}
\end{equation}

\paragraph{Conditional density.}
Denote the normal density of mean $m$ and variance $v$ by
$\phi(y;m,v)$. In the branch that measures $x$, the output
contains both a measurement fluctuation and preparation noise.
In the $p$ branch, the $x$ outcome is independent of the modulation.
Consequently,
\begin{align}
 p_x(y\mid U_x,U_p)
 ={}&(1-f)\phi(y;\sqrt{T_0}U_x,\sigma_0^2)\nonumber\\
 &+w_x\phi(y;\sqrt{T_0}U_x,\sigma_0^2+T_0s)\nonumber\\
 &+w_p\phi(y;0,n_0+T_0/s).
 \label{eq:gen-cv-mixture-density}
\end{align}
The $p$ density interchanges $x$ and $p$.
For independent pulses, maximise the product of the conditional
densities over the weight triangle. An independent validation block
can check the predicted distribution. Partial interception typically
produces a non-Gaussian mixture, so Gaussian variance intervals require
separate justification.

\paragraph{Moments.}
Integrating Eq.~\eqref{eq:gen-cv-mixture-density} over the modulation
gives, with $V=V_{\!M}+1$,
\begin{align}
 C_x&=C^0(1-w_p),\label{eq:gen-cv-cx}\\
 C_p&=C^0(1-w_x),\label{eq:gen-cv-cp}\\
 W_x&=T_0\bigl[(1-f)V+w_x(V+s)+w_p s^{-1}\bigr]+n_0,
 \label{eq:gen-cv-wx}\\
 W_p&=T_0\bigl[(1-f)V+w_p(V+s)+w_x s^{-1}\bigr]+n_0.
 \label{eq:gen-cv-wp}
\end{align}
The lost modulation can reduce the unconditional variance. The
calibrated residual is obtained from
\begin{equation}
 T_0d_j=W_j-2\sqrt{T_0}C_j+T_0 V_{\!M}-\sigma_0^2 .
 \label{eq:cv-fixed-gain-expansion}
\end{equation}
Substitution gives Eq.~\eqref{eq:gen-cv-noise-response}. Fitting
the gain removes $V_{\!M}(t_j-\sqrt{T_0})^2$ from the residual variance,
so that
\begin{align}
 \operatorname{Var}(Y_x-t_xU_x)
 &=\sigma_0^2+T_0(d_x-V_{\!M}w_p^2),\nonumber\\
 \operatorname{Var}(Y_p-t_pU_p)
 &=\sigma_0^2+T_0(d_p-V_{\!M}w_x^2).
 \label{eq:gen-cv-residual-fitted}
\end{align}
The sum and difference of the fixed-gain residuals yield
\begin{equation}
 \boxed{\begin{aligned}
 f&=\frac{d_x+d_p}{s+h},\\
 z&=\frac12\left[
 1+\frac{(s+h)(d_x-d_p)}{(s-h)(d_x+d_p)}\right],
 \end{aligned}}
 \label{eq:gen-cv-fz-noise}
\end{equation}
for $f>0$ and $s\ne h$. Since $s+s^{-1}\geq2$, one has $s+h>0$.
For coherent resend and $V_{\!M}=1$, the two residuals coincide and
Eq.~\eqref{eq:gen-cv-fz-covariance} still recovers the weights. This
last equation gives a method-of-moments estimator upon sample
substitution. Estimates outside the weight triangle call for a
constrained fit or joint confidence region. At $f=0$, $z$ is
unidentifiable.

\paragraph{Known resend gains.}
Multiplying the two measured means by $g_x$ and $g_p$, respectively, gives
\begin{equation}
 \begin{pmatrix}r_x\\r_p\end{pmatrix}
 =\begin{pmatrix}1-g_x&1\\1&1-g_p\end{pmatrix}
 \begin{pmatrix}w_x\\w_p\end{pmatrix}.
 \label{eq:gen-cv-gain-response}
\end{equation}
Writing $D=g_x+g_p-g_xg_p$, the inverse is
\begin{align}
 w_x&=\frac{r_p-(1-g_p)r_x}{D},\label{eq:gen-cv-gain-inverse-x}\\
 w_p&=\frac{r_x-(1-g_x)r_p}{D},\qquad D\ne0.
 \label{eq:gen-cv-gain-inverse-p}
\end{align}
This inverse uses a fixed $T_0$. An unknown gain or a change in
downstream transmission can be confounded with a change in the weights.

\subsection{Heterodyne measurement and coherent preparation}

For a coherent input, each rescaled heterodyne output has noise
variance two around Alice's modulation. One unit comes from the
input and the other from the measurement. Preparing a coherent state
adds one unit. Relative to the original coherent-state variance of
one, the increase is therefore two. With the same downstream channel,
the conditional homodyne density for either quadrature is
\begin{align}
 p_j(y\mid U_j)={}&(1-f)\phi(y;\sqrt{T_0}U_j,\sigma_0^2)\nonumber\\
 &+f\phi(y;\sqrt{T_0}U_j,\sigma_0^2+2T_0).
 \label{eq:cv-het-mixture-density}
\end{align}
Both terms have the same mean. Hence $T_j=T_0$ and the residual
variance is $\sigma_0^2+2T_0 f$, proving
Eq.~\eqref{eq:gen-cv-heterodyne-f}.

\subsection{From classical moments to the quantum covariance matrix}
\label{subsec:gen-cv-eb-covariance}

For the trusted Gaussian-modulated coherent-state source, a virtual
two-mode squeezed source supplies an equivalent entanglement-based
description~\cite{gen_grosshans2003virtual}.

Use $\mathsf A,\mathsf B$ for the two quantum modes, to distinguish
them from Alice's classical modulation.  Their covariance matrix has
the block form
\begin{equation}
 \gamma_{\mathsf A\mathsf B}
 =\begin{pmatrix} A&C\\C^{\mathsf T}&B\end{pmatrix},
 \qquad A=V I_2,\quad V=V_{\!M}+1.
 \label{eq:gen-cv-gamma-block}
\end{equation}
Its entries are symmetrically ordered quadrature covariances and obey
$\gamma_{\mathsf A\mathsf B}+i\Omega\geq0$, where
$\Omega=\bigoplus_{k=1}^{2}\left(\begin{smallmatrix}0&1\\-1&0\end{smallmatrix}\right)$.
Let $M$ denote the measured $2\times2$ cross-covariance matrix between
$(U_x,U_p)$ and Bob's quadrature outcomes.  Alice's virtual heterodyne
measurement produces the coherent-state ensemble after rescaling by
$\sqrt{(V-1)/(V+1)}$ and reversing the $p$ sign.  Consequently,
\begin{equation}
 C=\sqrt{\frac{V+1}{V-1}}\,Z M,
 \qquad Z=\operatorname{diag}(1,-1).
 \label{eq:gen-cv-classical-quantum-covariance}
\end{equation}
For instance, this rescaling takes the classical covariance
$\sqrt T V_{\!M}$ to the quantum covariance $\sqrt{T(V^2-1)}$.

With homodyne data, the diagonal entries of $B$ are the two output
variances.  Measuring only $x$ and $p$ does not determine the local
symmetrised covariance $B_{xp}$. An additional measurement at
$\vartheta=\pi/4$ of $\widehat x_\vartheta=\widehat x\cos\vartheta+
\widehat p\sin\vartheta$ gives
\begin{equation}
 B_{xp}=\operatorname{Var}(Y_{\pi/4})-
 \frac{\operatorname{Var}(Y_x)+\operatorname{Var}(Y_p)}{2}.
 \label{eq:gen-cv-extra-angle}
\end{equation}
Alternatively, ideal heterodyne data give
$B=\operatorname{Cov}((Y_x,Y_p)^{\mathsf T})-I_2$, where the covariance on the
right is the full covariance matrix of the outcome vector.
Unmeasured covariance entries may also be left free and optimised
over all compatible physical matrices, at the cost of a weaker
security bound.

For an aligned phase-insensitive channel, Eq.~\eqref{eq:gen-cv-gamma-block}
reduces to
\begin{equation}
 A=aI_2,\quad B=bI_2,\quad C=cZ,
 \label{eq:gen-cv-standard-form}
\end{equation}
where
\begin{equation}
 a=V,\qquad b=1+T(V_{\!M}+\xi),\qquad
 c=\sqrt{T(V^2-1)}.
 \label{eq:gen-cv-abc}
\end{equation}
For the phase-sensitive homodyne mixture the two axes must be
retained separately. In the aligned model one obtains
\begin{align}
 C&=\sqrt{T_0(V^2-1)}\,
 \operatorname{diag}(1-w_p,-(1-w_x)),\nonumber\\
 B&=\operatorname{diag}(W_x,W_p).
 \label{eq:gen-cv-mixture-eb}
\end{align}
These predictions can be compared with independent covariance data.

\subsection{Gaussian Holevo bound and classical information}
\label{subsec:gen-cv-holevo}

For reverse reconciliation, Bob's classical variable is the reference
key variable and Eve's information is bounded by the Holevo quantity
\begin{equation}
 \chi(E:Y)=S(\rho_E)-
 \int dy\,p(y)S(\rho_{E\mid y}),
 \label{eq:gen-cv-holevo-definition}
\end{equation}
where $S(\rho)=-\operatorname{Tr}(\rho\log_2\rho)$.
The integration is two-dimensional for a heterodyne outcome.
The conditional states retain Eve's quantum side information for
reverse reconciliation~\cite{devetakwinter2005}.

For the Gaussian-modulated protocols and Gaussian measurements
considered here, Gaussian extremality permits a worst-case Holevo
bound from a compatible covariance matrix, without claiming that the
observed mixture itself is Gaussian~\cite{gen_navascues2006,gen_garciapatron2006}.
We now write that bound explicitly.  Define
\begin{align}
 \Delta&=\det A+\det B+2\det C,\nonumber\\
 \nu_\pm&=\sqrt{\frac{\Delta\pm
 \sqrt{\Delta^2-4\det\gamma_{\mathsf A\mathsf B}}}{2}},
 \label{eq:gen-cv-symplectic-eigenvalues}\\
 g(u)&=(u+1)\log_2(u+1)-u\log_2u,
 \qquad g(0)=0.
 \label{eq:gen-cv-bosonic-entropy}
\end{align}
Physical covariance matrices have $\nu_\pm\geq1$.
The Gaussian joint entropy is
$S_G(\mathsf A\mathsf B)=
\sum_{k\in\{+,-\}}g((\nu_k-1)/2)$.

For ideal homodyne measurement of $x$ on Bob's mode, put
$\Pi_x=\operatorname{diag}(1,0)$.  The conditional covariance of
Alice's mode is
\begin{equation}
 \begin{aligned}
 A_{\mid x}&=A-C(\Pi_x B\Pi_x)^{\rm MP}C^{\mathsf T},\\
 \nu_{c,x}&=\sqrt{\det A_{\mid x}},
 \end{aligned}
 \label{eq:gen-cv-hom-conditional}
\end{equation}
where $\rm MP$ denotes the Moore--Penrose inverse. Interchange the
quadratures for $p$ homodyne.  For ideal heterodyne,
\begin{equation}
 \begin{aligned}
 A_{\mid\mathrm{het}}&=A-C(B+I_2)^{-1}C^{\mathsf T},\\
 \nu_{c,\mathrm{het}}&=\sqrt{\det A_{\mid\mathrm{het}}}.
 \end{aligned}
 \label{eq:gen-cv-het-conditional}
\end{equation}
Both measurements are rank one in the appropriate limiting sense.
Giving Eve a purification of the Gaussian two-mode state therefore
leaves a pure Alice--Eve state for each measurement result. Its
two marginal entropies agree, giving
\begin{equation}
 \chi_G^{(m)}(E:Y)=
 \sum_{k\in\{+,-\}}g\!\left(\frac{\nu_k-1}{2}\right)
 -g\!\left(\frac{\nu_{c,m}-1}{2}\right),
 \label{eq:gen-cv-holevo-explicit}
\end{equation}
for $m=x,p,$ or ${\rm het}$.  Trusted noisy detection requires the
corresponding receiver ancillas in this purification calculation.
Eqs.~\eqref{eq:gen-cv-hom-conditional}--\eqref{eq:gen-cv-holevo-explicit}
use ideal detection and attribute channel noise to Eve.

In the phase-insensitive case, the ingredients simplify to
\begin{align}
 \Delta&=a^2+b^2-2c^2,
 &\det\gamma_{\mathsf A\mathsf B}&=(ab-c^2)^2,
 \label{eq:gen-cv-standard-invariants}\\
 \nu_{c,\rm hom}&=\sqrt{a\left(a-\frac{c^2}{b}\right)},
 &\nu_{c,\rm het}&=a-\frac{c^2}{b+1}.
 \label{eq:gen-cv-standard-conditionals}
\end{align}
The Gaussian classical mutual informations, in bits per retained
mode, are
\begin{align}
 I_G^{\rm hom}
 &=\frac12\log_2\!\left(1+\frac{T V_{\!M}}{1+T\xi}\right),
 \label{eq:gen-cv-ig-hom}\\
 I_G^{\rm het}
 &=\log_2\!\left(1+\frac{T V_{\!M}}{2+T\xi}\right).
 \label{eq:gen-cv-ig-het}
\end{align}
They equal the actual mutual informations for a Gaussian joint
distribution.  A partial interception mixture need not satisfy that
equality.  Nevertheless, Gaussian Alice modulation gives a useful
covariance-only lower bound even for non-Gaussian Bob data.  To see
this for one real modulation variable, set
$\alpha=\operatorname{Cov}(U,Y)/\operatorname{Var}(Y)$.  Then
\begin{align}
 h(U\mid Y)&=h(U-\alpha Y\mid Y)\nonumber\\
 &\leq h(U-\alpha Y)\nonumber\\
 &\leq\frac12\log_2\!\left[
 2\pi e\left(V_{\!M}-\frac{\operatorname{Cov}(U,Y)^2}
 {\operatorname{Var}(Y)}\right)\right].
 \label{eq:gen-cv-entropy-regression}
\end{align}
Since $h(U)=\tfrac12\log_2(2\pi e V_{\!M})$, subtraction proves
$I(U;Y)\geq I_G(U;Y)$.  The vector version replaces variances by
covariance determinants and uses the best linear predictor.  Thus,
if $\Sigma_U$ and $\Sigma_Y$ are the classical modulation and outcome
covariances and $M_m$ is their cross-covariance,
\begin{equation}
 I_G^{(m)}=\frac12\log_2
 \frac{\det\Sigma_U}
 {\det(\Sigma_U-M_m\Sigma_Y^{-1}M_m^{\mathsf T})}.
 \label{eq:gen-cv-ig-general}
\end{equation}
For heterodyne $\Sigma_Y=B+I_2$. For one homodyne setting $\Sigma_Y$
is the corresponding scalar variance. These bounds assume Gaussian
modulation and no outcome-dependent postselection. Discrete
modulation requires its own source model and security argument.

Substitution of Eqs.~\eqref{eq:gen-cv-holevo-explicit}
and~\eqref{eq:gen-cv-ig-general} into the reverse-reconciliation
bound gives Eq.~\eqref{eq:gen-cv-final-rate}. For publicly announced
settings, take the expectation of the two terms over the retained
settings before taking the infimum over a common physical covariance.
The efficiency $0<\beta\leq1$ must reflect the reconciliation
performance achieved on the actual distribution. Conversion to a
rate per emitted mode also requires the retention probability.

The set $\mathcal C_{\rm PE}$ must allow all physical matrices consistent
with the observations, including uncertainty in unmeasured entries.
Restricting it to the diagnostic family would impose that family on the
adversary. Substituting a confidence set into the asymptotic expression
alone gives no composable finite-key guarantee. Such a proof must
account for discretisation, energy control, reconciliation leakage,
smoothing, privacy amplification and the assumed attack class.

\section{Reproducing the BBM92 simulation}
\label{app:attack-simulation}

\subsection{Optical budgets and apparatus}
\label{app:configuration}
\label{app:optical-layer}

Figure~\ref{fig:madqci-topology} associates each span with its
published end-to-end optical budget~\cite{optical2026}. The model
applies the quoted loss once, on Bob's path. Adding a separate
fibre-loss term proportional to length would count attenuation
twice. The simulated wavelength is $1550~\mathrm{nm}$. The
published budgets are treated as nominal inputs because the
loss-measurement wavelength is unspecified in the network figure.
Table~\ref{app:tab:inputs} gives the independent bench and acquisition
settings. The static rotation and phase offsets are both zero.

\begin{figure*}[t]
\centering
\begin{minipage}[c]{.53\textwidth}
\centering
\begin{tikzpicture}[x=1cm,y=1cm,font=\small,
  l8dot/.style={circle,fill=UPMBlue,draw=white,line width=.55pt,
    inner sep=2.28pt},
  l8active/.style={l8dot,fill=Coral,inner sep=2.75pt},
  l8edge/.style={draw=UPMBlue!72,line width=.84pt},
  l8edgeid/.style={inner sep=.65pt,fill=white,text=UPMBlue,
     font=\footnotesize}]
\coordinate (l8ron) at (0,2.1);
\coordinate (l8jote) at (1.7,2.1);
\coordinate (l8tin) at (1.7,3.8);
\coordinate (l8vedo) at (3.6,2.1);
\coordinate (l8norte) at (5.6,2.1);
\coordinate (l8con) at (7.5,3.8);
\coordinate (l8dis) at (7.5,2.1);
\coordinate (l8jano) at (3.6,.24);
\coordinate (l8quinto) at (5.6,.24);
\foreach \p/\q/\id in {ron/jote/1,jote/tin/2,jote/vedo/3,vedo/norte/4,
     norte/con/5,norte/dis/6,con/dis/7,jano/quinto/9}
   \draw[l8edge] (l8\p)--node[l8edgeid]{L\id}(l8\q);
\draw[Coral,line width=1.6pt] (l8vedo)--
   node[l8edgeid,text=Coral,font=\footnotesize]{L8}(l8jano);
\foreach \p/\placement/\n in {ron/above/Quir\'on,jote/below/Quijote,
    tin/above/Quint\'in,norte/below/Norte,con/above/Concepci\'on,
    dis/below/Distrito,quinto/below/Quinto}
    \node[l8dot,label={\placement:\n}] at (l8\p) {};
\node[l8active,label=above:Quevedo] at (l8vedo) {};
\node[l8active,label=below:Quijano] at (l8jano) {};
\end{tikzpicture}
\end{minipage}
\hfill
\begin{minipage}[c]{.45\textwidth}
\centering
\small
\begin{tabular}{@{}llrr@{}}
\toprule
Link & Endpoints & km & dB \\
\midrule
L1 & Quir\'on--Quijote & 24.5 & 8.72 \\
L2 & Quijote--Quint\'in & 24.1 & 7.47 \\
L3 & Quijote--Quevedo & 7.8 & 4.00 \\
L4 & Quevedo--Norte & 3.9 & 3.00 \\
L5 & Norte--Concepci\'on & 8.1 & 2.90 \\
L6 & Norte--Distrito & 15.0 & 8.30 \\
L7 & Concepci\'on--Distrito & 15.3 & 14.30 \\
\textbf{L8} & \textbf{Quevedo--Quijano} & \textbf{33.1} & \textbf{11.80} \\
L9 & Quijano--Quinto & 1.9 & 1.90 \\
\bottomrule
\end{tabular}
\end{minipage}
\caption{Connectivity and optical inputs of the nine-link family
used for the BBM92 example. The diagram is schematic. Lengths and
losses follow the MadQCI architecture in Ref.~\cite{optical2026}.
The highlighted span, L8, is the longest in the set. L7 has the
largest attenuation.}
\label{fig:madqci-topology}
\label{fig:madqci-budgets}
\end{figure*}

\begin{table}[t]
\caption{Bench parameters and acquisition controls for L8. Rates
refer to each output detector per second of live gate time.
The two basis choices are independent.}
\label{app:tab:inputs}
\label{tab:l8-stack-controls}
\centering
\small
\begin{tabular}{@{}ll@{}}
\toprule
Quantity & Setting \\
\midrule
Mean pairs per gate $\mu$ & $0.02$ \\
Pair visibility $V$ & $0.98$ \\
Detector efficiencies $\epsilon_A,\epsilon_B$ & $0.25$ each \\
Local losses $\ell_A,\ell_B$ & $1~\mathrm{dB}$ each \\
Gate width $w$ & $1~\mathrm{ns}$ \\
Rms jitter $\sigma_A,\sigma_B$ & $0.2~\mathrm{ns}$ each \\
Dark rates on both arms & $100~\mathrm{s}^{-1}$ each \\
Additional background $(A,B)$ & $(0,1000)~\mathrm{s}^{-1}$ \\
Recovery time & $5~\mu\mathrm{s}$ \\
\midrule
Pulse frequency $F_{\rm p}$ & $100~\mathrm{kHz}$ \\
Probability of $Z$ on each arm & $1/2$ \\
Accepted records per block & $10\,000$ \\
Independent blocks & $50$ \\
Null replicas $\MCN$ & $1999$ \\
Master seed & \texttt{20260912} \\
\bottomrule
\end{tabular}
\end{table}

For a centred gate the Gaussian acceptance is
$G_s=\operatorname{erf}[w/(2\sqrt{2}\sigma_s)]$. The effective
efficiencies and mean counts from detector noise are
\begin{align}
  \eta_A&=\epsilon_A10^{-\ell_A/10}G_A,\nonumber\\
  \eta_{Bj}&=\epsilon_B10^{-(\ell_B+\Loss_j)/10}G_B,
       \label{eq:l8-effective-efficiencies}\\
  (d_A,d_B)&=(10^{-7},1.1\times10^{-6}).
       \label{eq:l8-background}
\end{align}
The rates already refer to detected counts. The probability of a
background click at one output of receiver $s$ is $1-e^{-d_s}$,
without a further efficiency factor. A configuration is admissible
only if the gate plus recovery time fits within the pulse period.
Recovery is used solely for this check. The model assumes
independent gates and omits dynamic dead-time suppression,
afterpulsing and drift.

\subsection{From one emitted pair to a gate record}
\label{app:objects}
\label{app:attack-channel}
\label{app:single-pair-mask}

A gate record consists of a basis pair $(\nu_A,\nu_B)$ and four
Boolean indicators $m=(A_0,A_1,B_0,B_1)$. There are four basis
pairs and 16 detector masks. Two distributions over these 64
categories are constructed with the same apparatus settings.
One has $f=0$ and defines the reference. The other generates the
data using Eq.~\eqref{eq:l8-injected-lambda}.

For Alice's bit $r$ in basis $\nu_A$, Bob's conditional Bloch
vector before intervention is $(-1)^rV\mathbf e_{\nu_A}$ in
the aligned convention. Averaging over the possible interventions
on each independently generated pair maps the components to
\begin{equation}
  (x,y,z_{\rm B})\longmapsto
  \big((1-fz)x,(1-f)y,[1-f(1-z)]z_{\rm B}\big).
  \label{app:eq:bloch-map}
\end{equation}
Here $z_{\rm B}$ denotes a Bloch coordinate and $z$ is the basis
preference. If $v_{\nu_B}$ is the output component in Bob's basis,
the joint Born weight of logical outcomes $(r,s)$ is
\begin{equation}
  P(r,s\mid\nu_A,\nu_B)
    =\frac{1+(-1)^s v_{\nu_B}}4 .
  \label{app:eq:born}
\end{equation}
For each $(r,s)$ the corresponding one-pair masks
$\varnothing,A_r,B_s,A_r\lor B_s$ have respective conditional
weights
\begin{align*}
 &(1-\eta_A)(1-\eta_{Bj}),\qquad \eta_A(1-\eta_{Bj}),\\
 &(1-\eta_A)\eta_{Bj},\qquad\qquad\;\; \eta_A\eta_{Bj}.
\end{align*}
Multiplication by the Born weights and summation over $(r,s)$
give a normalised one-pair mask law $P_1$ for each basis pair.

\subsection{Multipair gates, sifting and double clicks}
\label{app:multipair}
\label{app:64model}
\label{app:double-clicks}
\label{app:two-models}

A threshold output records whether any detection occurred. With
$P_0$ concentrated on the empty mask, the Boolean OR convolution
and Poisson mixture are
\begin{align}
 P_{n+1}(m)&=\sum_{m_1\lor m_2=m}P_n(m_1)P_1(m_2),
      \label{app:eq:or-convolution}\\
 P_{\rm sig}(m)&=\sum_{n\ge0}e^{-\mu}\frac{\mu^n}{n!}P_n(m).
      \label{app:eq:poisson}
\end{align}
The sum is truncated when the remaining Poisson weight is bounded
by $10^{-24}$ and the mixture is renormalised. For instance, if
$n+2>\mu$, the tail after term $n$ is at most
$e^{-\mu}\mu^{n+1}/[(n+1)!(1-\mu/(n+2))]$ by the ratio of
successive weights. The assumed Poisson source can be replaced by
a different independently calibrated pair-number law if the
conditional pair model remains valid.

Convolve the mixture with the four independent background masks
and multiply by the probability of the basis pair ($1/4$ here).
A gate is accepted if the bases match and each arm has at least
one click. A single output fixes the bit on its arm. Each double
click is resolved by a separate fair random bit. The physical mask is preserved for diagnostics.
The eight logical counts are stored in the order
\begin{equation}
  \begin{gathered}
   ZZ_{00},ZZ_{01},ZZ_{10},ZZ_{11},\\
   XX_{00},XX_{01},XX_{10},XX_{11}.
  \end{gathered}
 \label{app:eq:eight-categories}
\end{equation}
Using fractional weights is equivalent for computing probabilities.
Integer samples require random assignment.

\subsection{Fixed-success sampling and rate estimates}
\label{app:acquisition}
\label{app:stopped-estimators}

Let $\mathcal A$ denote the accepted subset of the 64 categories
and $\mathbf p$ the full one-gate law. For $r_\ast=10\,000$
successes and $p_\ast=\sum_{i\in\mathcal A}p_i=\Coinc_8/2$, the
number of failures before the last success obeys
\begin{equation}
 F_{\rm fail}\sim\operatorname{NegBin}(r_\ast,p_\ast),\qquad
 N_{\rm gates}=r_\ast+F_{\rm fail}.
 \label{app:eq:negative-binomial}
\end{equation}
Given $F_{\rm fail}$, draw independent multinomial vectors of
sizes $r_\ast$ and $F_{\rm fail}$ from the respective laws
$\mathbf p\mid\mathcal A$ and $\mathbf p\mid\mathcal A^c$.
Conditional on the sequence of success indicators, the category
of each gate is independent with its corresponding restricted
law. Thus this algorithm reproduces the stopped counts without
iterating over every rejected gate. It does not preserve the
temporal ordering required by a model with memory.

For a success probability $p$ and a stop at $r>1$ successes,
the total number of trials $T$ satisfies
\begin{align}
 \ex\left[\frac{r-1}{T-1}\right]
 &=\sum_{t=r}^{\infty}\binom{t-2}{r-2}p^r(1-p)^{t-r}
 =p .
 \label{app:eq:fixed-success-yield}
\end{align}
Hence the sifted yield estimate is
$(r_\ast-1)/(N_{\rm gates}-1)$. For heralded reception,
let $H$ count gates with matching bases and at least one Alice
click. Among these heralds, the acquisition stops at $r_\ast$
Bob detections. The same identity gives $(r_\ast-1)/(H-1)$ as
an unbiased estimate of $\Coinc_8/(1-e^{-a_8})$. Mixing a sifted
numerator with an unsifted herald count would introduce a factor
of two. In the
logical record the errors are estimated separately by
$D_\nu/n_\nu$ whenever $n_\nu>0$.

\subsection{Block generation and independent analysis}
\label{app:blocks}
\label{app:parallel}
\label{app:campaign-metacode}
\label{app:independent-analysis}

The MadQCI BBM92 Monte Carlo simulator (version 2.1.0, C++17, GCC 14.2.0)
assigns each block a pseudorandom stream determined by the master
seed, dataset, link, acquisition mode and block index. Scheduling
the blocks on different threads leaves this assignment unchanged.
The following pseudocode specifies the statistical experiment.
Exact replication of the individual draws additionally requires the
same implementation of seed derivation and random sampling.

\begin{lstlisting}[language={},label={app:code:campaign}]
For each link j:
  P0 = gate_law(calibration[j], f=0)
  P  = gate_law(calibration[j], f, z)
  Save logical_law(P0 | accepted)
  For each block e:
    Initialise stream for (dataset,j,mode,e)
    F = failures_before(10000, P(accepted))
    A = multinomial(10000, P | accepted)
    B = multinomial(F, P | rejected)
    Save physical masks A+B and gate totals
    Save eight counts after resolving A
\end{lstlisting}

\noindent
Pool integer counts before forming the error fractions. Using only
the reference logical law and the pooled counts, compute the Pearson
discrepancy and generate the $\MCN$ multinomial null replicas.
Compute the rank $p$-value and the two upper binomial tails for
each link. Apply Holm's procedure to the complete family. Report
the separate component estimates under the specified response
model. The injected $(f,z)$ are disclosed for the comparison
in Fig.~\ref{fig:l8-qber-decision}.

\subsection{Outputs and checks}
\label{app:exports}
\label{app:diagnostic-tests}
\label{app:self-tests}
\label{app:experimental-translation}

The file \texttt{runs.csv} records the exposures, counts and
errors for each block. The physical mask counts are available in
\texttt{click\_patterns.csv}. For each model the simulator exports
the one-gate probabilities in \texttt{probabilities.csv} and the
conditional probabilities for accepted events in
\texttt{mark\_probabilities.csv}. It also saves the model and
campaign summaries in \texttt{model.csv} and \texttt{summary.csv}
alongside a copy of the configuration and the optical budgets.

To reproduce the rank test one needs both the counts and the
stream used to generate null replicas. For the L8 check, we used
NumPy 2.3.5 with \texttt{default\_rng(20260912)} and a single call to
\texttt{multinomial} with size $1999$, total $500\,000$ and the
reference vector
\begin{equation}
 \mathbf p^0_8=\tfrac14(\mathbf v,\mathbf v),\qquad
 \mathbf v=(1-q^0,q^0,q^0,1-q^0),
\end{equation}
where $q^0$ is computed from Eq.~\eqref{eq:l8-null-qber} with the
unrounded optical parameters. In the order of
Eq.~\eqref{app:eq:eight-categories}, Table~\ref{tab:l8-pooled} then
determines all three tests. The exact binomial limits and their
component images are, to six decimal places,
\begin{align*}
 q_{8,Z}&\in[0.051065,0.053059],\\
 q_{8,X}&\in[0.031958,0.033558],\\
 \lambda_{8,Z}&\in[0.067229,0.071373],\\
 \lambda_{8,X}&\in[0.027529,0.030855].
\end{align*}

For Eq.~\eqref{eq:symmetry} order the pairs as equal then unequal
in $Z$, followed by equal then unequal in $X$. With a fresh
NumPy stream seeded by $20260913$, draw a $1999\times4$ array
using \texttt{binomial} with the vector of pair totals and success
probability $1/2$. Of these rows, $1689$ give a statistic at least
as large as observed. The conditional law removes the unknown QBERs
without estimating them on the test sample.

For comparison, averaging the 50 block error rates with equal
weights in each basis gives
\begin{align*}
 (\bar q_Z,\bar q_X)&\simeq(0.0520586,0.0327504),\\
 (\widetilde f,\widetilde z)&\simeq(0.098469,0.296295).
\end{align*}
The difference from Eq.~\eqref{eq:l8-fz-hat} reflects variation
in the basis totals across blocks. Pooling the counts implements
the likelihood of Appendix~\ref{app:statistics}.

The implementation checks normalisation, nonnegativity, the Poisson
tail bound, zero counts in impossible categories, the sum of mask
counts against the gate total, $n_Z+n_X=r_\ast$, and
$0\le D_\nu\le n_\nu$. An explicit pair-by-pair simulation checks
the aggregate probability model. Repeated blocks check the stopped
estimators against their expectations. Exposure and blockwise
error-rate homogeneity can be assessed separately with the
negative-binomial law and a common-rate parametric bootstrap.
These diagnostics do not enter the three tests per link.

In a field implementation one would retain independently calibrated
values or uncertainty bounds for the source, timing, losses,
background and receiver response. Subsequent blocks of experimental
counts would replace the generator output, with the same selection
and double-click rules and a test accounting for calibration
uncertainty. The simulation ends at the physical and logical
statistics, before any key distillation.
% The bibliography is supplied in full, with no external .bbl file.
\makeatletter
\let\auto@bib@innerbib\@empty
\let\write@bibliographystyle\relax
\makeatother

\end{document}